\documentclass{aa}  

\usepackage[T2A,T1]{fontenc}
\usepackage{graphicx}
\usepackage{amsmath}
\usepackage{txfonts}
\usepackage[hidelinks]{hyperref}
\usepackage[section]{placeins}
\usepackage{tikz}
\usetikzlibrary{arrows.meta,calc}

\newcommand{\TF}[1]{\mathcal{F}\mathopen{}\left\{ #1 \right\}\mathclose{}}
\newcommand{\TFI}[1]{\mathcal{F}^{-1}\mathopen{}\left\{ #1 \right\}\mathclose{}}
\newcommand{\TR}[1]{\mathcal{R}\mathopen{}\left\{ #1 \right\}\mathclose{}}
\newcommand{\e}[1]{\mathrm{e}^{#1}}
\newcommand{\im}{\mathrm{i}}
\newcommand{\dd}{\;\mathrm{d}}
\newcommand{\dda}{\;\mathrm{d}^2}
\newcommand{\Tau}{\mathrm{T}}

\makeatletter
\newdimen\vp@len \newbox\vp@box
\newcommand{\vp@angle}{20}  
\newcommand{\vp@over}[2]{
  \setbox\vp@box\hbox{$\m@th#1#2$}\vp@len=\vp@f\wd\vp@box
  \hbox to\z@{\hbox to\wd\vp@box{\hss$\m@th#1\vcenter{\hbox{
    \rotatebox[origin=c]{\vp@angle}{\rule{\vp@len}{0.4pt}}}}$\hss}\hss}}
\newcommand{\pvint}{\def\vp@f{0.8}\mathop{\mathpalette\vp@over{\int}}\!\int}
\newcommand{\pviint}{\def\vp@f{0.8}\mathop{\mathpalette\vp@over{\iint}}\!\iint}
\makeatother

\begin{document}

\title{An analytic model of the vortex coronagraph}
\author{O. Herscovici-Schiller\corrauth{olivier.herscovici@onera.fr} }
\institute{DTIS, ONERA, Université Paris-Saclay, 91123 Palaiseau, France}
\date{\today}

\abstract
{The vortex coronagraph is a candidate for future exoplanet imaging missions such as the Habitable Worlds Observatory. Its theory and its numerical simulation are delicate because the light goes through the focal plane, where the ideal phase mask is singular at the centre and infinite in extent.}
{My objective is to give an analytic expression of the field in the Lyot plane of a vortex coronagraph for realistic pupils with obstructions, spiders, segments and aberrations.}
{I write the propagation of monochromatic light from the entrance pupil plane to the Lyot plane through a vortex as an iterated Ahlfors--Beurling transform. That way, light propagation is written as a single integral transform from pupil plane to pupil plane, avoiding the focal plane entirely. This formulation is well-suited to boundary integral techniques that turn the field in the Lyot plane into line integrals along the edges of the pupil.}
{This method yields analytic expressions for the field in the Lyot plane for any pupil whose edges are line segments and circular arcs, including central obstructions, spiders and segmented pupils, and for any aberration or apodisation that is polynomial on each segment, such as pistons, or small tip-tilts through their Taylor expansion. These expressions also give the sensitivity of the field to the aberrations and to the geometry of the segments. I show analytically that there can be an on-axis leak if the order of symmetry of the pupil divides the charge of the vortex. I perform a first comparison with the simulation code HCIPy.}
{This model can be used as a discretisation-free reference for simulators. It also gives closed-form segment-level sensitivities for cophasing, and it could be used for the analytic optimisation of pupils and apodisers for future missions.}
\keywords{methods: analytical -- instrumentation: high angular resolution -- techniques: high angular resolution -- methods: numerical -- telescopes}
   \maketitle
\nolinenumbers
\section{Introduction}
\label{sec:introduction}
    The direct imaging of exoplanets is notoriously difficult because of the low angular separation and high contrast between the star and the planet \citep{galicher2023imaging, kenworthy2025high}. Current ground-based and space-based observatories use coronagraphs to address the enormous contrast between an Earth-like planet and a Sun-like star, which is of the order of $10^{-10}$ in the visible.\footnote{Starshades are also studied, see e.g.\ \cite{cash2006detection}.} Future observatories equipped with exoplanet imaging capabilities will use coronagraphs too. In particular, the vortex coronagraph \citep{mawet2005annular, foo2005optical} has received much attention, and is considered in the preparation of the future Habitable Worlds Observatory \citep{belikov2024coronagraph, desai2026dimpled, desai2026model}, for which the architectures currently studied have segmented primary mirrors~\citep{liu2026early}. However, the vortex coronagraph is a sophisticated object whose theory is delicate, as is its numerical simulation \citep{mazoyer2015active, orban2024vortex}.
    
    The theory of the vortex coronagraph has been the object of much effort, notably, from the analytic point of view, by \cite{carlotti2009phase, carlotti2013apodized, carlotti2014apodized, fogarty2017polynomial, mawet2013ring, jenkins2008optical} and \cite{ruane2018vortex}. To the best of my knowledge, closed-form results are restricted to circular and annular pupils with radial or Zernike apodisations~\citep{ruane2014zernike}; and numerical models for light propagation in real telescopes such as HCIPy~\citep{por2018high}, FALCO~\citep{riggs2018fast} or Asterix~\citep{mazoyer2026asterix} propagate the light through the focal plane, where the ideal vortex is singular at its centre and infinite in extent. Consequently, the aforementioned numerical models need to perform a multi-scale mesh refinement near the centre of the focal-plane phase mask~\citep{por2018high, mazoyer2015active}, sometimes combined with a numerical subtraction of the residual field of an unaberrated pupil~\citep{mazoyer2015active, orban2024vortex}.

    The idea at the heart of this article is to build on a remark I made in appendix A of~\cite{herscovici2018experimental}, while working with a four-quadrant phase mask coronagraph \citep{rouan2000four}, that propagation through the phase mask from the entrance pupil plane to the Lyot pupil plane could be seen as an integral transform (namely the Hilbert transform in the case of the four-quadrant phase mask coronagraph), while skipping the focal plane. To the best of my knowledge, there has not yet been a theory of the vortex phase mask coronagraph which uses a complex-analytic transformation from the entrance pupil to the Lyot pupil in order to describe light propagation. 

    In this paper, I write the propagation from the entrance pupil to the Lyot pupil as a complex-analytic integral transform, the iterated Ahlfors--Beurling transform, which is itself a power of the Riesz transform. Then, by using classic techniques of boundary reduction, I turn the field in the Lyot plane into line integrals along the edges of the pupil, which have closed forms for edges made of line segments and circular arcs, for any even charge, and for any field that is polynomial on each segment. This gives, without any discretisation, the field in the Lyot plane of obstructed and segmented pupils with pistons, small tip-tilts or other low-order aberrations on their segments, and its sensitivity to these aberrations and to the geometry of the segments. I also generalise known results on the effect of a central imperfection and of the finiteness of the extension of the mask, which has an impact for the gaps between segments.

    To give credit where credit is due (and I hope one will forgive me if one finds some lacking in this genealogy of ideas), a lot of the ideas that I build on in this paper have been in the literature for some time. I first encountered the idea to skip the focal plane and consider the operator which goes directly from a pupil plane to a pupil plane in Jean Gay’s appendix A in \cite{abe2003phase}; it was already present in \cite{carlotti2013apodized}, it was applied to the vortex in \cite{carlotti2014apodized} (although those results were limited by the finite extension of the focal-plane phase mask), and it is very explicit in section 2.2 of \cite{fogarty2017polynomial}, who gave closed-form expressions of this operator, but only for the charges 2, 4 and 6, for annular pupils, and for apodisations polynomial in the radius. 
    The idea to look at a focal plane mask as an integral operator is not originally mine either: I found it in \cite{abe2003phase} and references therein, and it has apparently been developed independently at least by \cite{fauvarque2019iquad} and \cite{laidlaw2026self} (see also the formalism of Fourier-filtering wavefront sensors by~\cite{fauvarque2016general}) and in other communities too (see e.g. \cite{lowenthal1967observation} and \cite{Larkin2001}).
    While preparing this article, I realised that the reduction of two-dimensional diffraction integrals to the edges of the aperture is already used in high-contrast imaging to model starshades, either through the boundary diffraction wave method~\citep{cady2012boundary}, or through closed-form Fourier transforms of polygonal approximations of the occulter~\citep{aime2024new, prunet2024computation}. 
    In mathematics, the Riesz transform was introduced for dimension greater than 1 by \cite{Tricomi1928}, it is named after \cite{Riesz1928}, and its Fourier symbol was first studied in \cite{Mikhlin1936}. The Beurling transform of the characteristic function of a polygon, which is the field of a charge-2 vortex for an unaberrated polygonal pupil, was apparently already known (of course, I found the reference only after I spent days making the calculation myself...), see equation~4.122 in \cite{astala2009elliptic}. \cite{Larkin2001} is the first explicit use of the Riesz transform that I found in optics.
    I relied heavily on sections 1.2 and 1.3 of \cite{dragivcevic2021analysis} for the theory presented in section~\ref{sec:propagation} of this paper as it contains all the necessary mathematics that are not covered in classic real and complex analysis textbooks.

    In section~\ref{sec:propagation}, I explain the scope and the formalism of the paper, and I write the propagation of light through a vortex coronagraph from the entrance pupil to the Lyot pupil as an integral transform.
    In section~\ref{sec:pupille_sans_aberration}, I reduce this transform to an integral over the boundary of the pupil when the field in the pupil belongs to a class of functions which comprises the unaberrated case, the differential pistons, and small aberrations, and I give exact expressions for edges made of line segments and circular arcs, which include most obstructed and segmented pupils that I am aware of. I also sketch how to proceed for an edge described by a polynomial.
    In section~\ref{sec:cophasage}, I give analytic expressions for the piston and tip-tilt of individual segments, which could be used for the fine cophasing of the primary, for generic low-order aberrations of small amplitude, and for the sensitivity of the field to the geometry of the pupil, its gaps and its spiders. I conclude that section with a remark on the on-axis leakage of pupils whose order of symmetry is compatible with the charge of the vortex phase mask.
        In section~\ref{sec:taille_finie}, I give the corrections due to a defect at the centre of the vortex phase mask and to its finite extension.
    In section~\ref{sec:classique}, I compare the analytic model on two segmented pupils with a widely used simulation code.

    I tried my best to keep most of the numerous equations of this paper in the appendices, and I only wrote the main results and the main ideas in the body of the article. For the sake of clarity, I introduced the analysis tools as footnotes when I first use them, I wrote the calculations in as much detail here as I did while I made the derivations, and I gave clear references when I do not derive a known mathematical result myself. That way, I hope that any interested reader can read the body of the paper without getting lost in interminable calculations.\footnote{If you are not familiar at all with complex analysis but want to get into the technical details of the proofs, I suggest you first read a primer on complex analysis for physicists such as the short one you can find in appendix B of \cite{lancaster2014quantum}.}

\section{Propagation from the entrance pupil to the Lyot pupil as an integral transform}
    \label{sec:propagation}
    \subsection{Formalism and notations}
        In this article, we study the propagation of light from the entrance pupil of a vortex phase mask coronagraph to the Lyot plane. 
        We will denote position variables by $z \in \mathbb{R}^2$ in the pupil planes and $\zeta \in \mathbb{R}^2$ in the focal plane. We will make the identification of them as belonging to $\mathbb{C}$, with the standard identification $z = x +\im y = r\e{\im t} $ where $x$ is the horizontal coordinate and $y$ the vertical coordinate, and $r$ is the radial coordinate and $t$ azimuthal coordinate. We will note $\zeta = \rho\e{\im \theta}$ the spatial frequency in the focal plane, i.e. the position in the focal plane divided by $\lambda f$ where $\lambda$ is the wavelength and $f$ is the focal length, so $\zeta = 1/D$ corresponds to an angular separation $\lambda/D$ on-sky for a pupil of diameter $D$. The origin of coordinates is $\zeta = 0$ at the centre of the phase mask. We will write $z^* = r\e{-\im t} = x - \im y $ the complex conjugate of $z$ and $\zeta^*$ the complex conjugate of $\zeta$. Note that we will often make $z$ and $z^*$ vary independently from one another, exactly in the same way that we make $x$ and $y$ vary independently from one another when taking partial derivatives in $\mathbb{R}^2$.\footnote{Precisely, we will use the Wirtinger derivatives defined by $\partial/\partial z = \bigl[\partial/\partial x + (1/\im)\,\partial/\partial y\bigr]/2$ and $\partial/\partial z^* = \bigl[\partial/\partial x - (1/\im)\,\partial/\partial y\bigr]/2$.}

        We use a scalar model for light propagation, using Fourier optics to describe Fraunhofer diffraction. The propagation from a pupil plane to a focal plane or from a focal plane to a pupil plane is modelled by a direct Fourier transform, defined as 
        \begin{equation}
            \TF{P} : \zeta\mapsto \iint_\mathbb{P} P(z) \e{-\im 2 \pi z \cdot \zeta } \dda z  
        \end{equation}
        where $z\cdot\zeta = r\rho\cos(\theta-t)$ is the usual scalar product in $\mathbb{R}^2$, $P$ is the field in the entrance pupil and $\mathbb{P}$ is the support of the pupil, i.e. if $z\not\in \mathbb{P}$ then $P(z) = 0$.

    \subsection{Model of the vortex coronagraph}
        We model the effect of a vortex phase mask of charge $2n$ in the focal plane by a multiplication by $\e{-\im 2 n \theta}$. The sign convention we choose is to count positively the charges that make the phase rotate clockwise. When we will extend the theory to finite-sized vortex phase masks with a central imperfection, we will write $\tau$ the transmittance of the central imperfection of radius $\omega$, and $\Tau$ the transmittance of the zone beyond the vortex phase mask of radius $\Omega$. Both $\omega$ and $\Omega$ are in the same units as $\zeta$.

        With our notations, in the framework of Fourier optics, the usual way to describe the electric field in the Lyot plane is to simply write the successive propagations as Fourier transforms.
        \begin{equation}
            E(z) = \TF{\e{-\im2n\theta}\TF{P}(\rho \e{\im \theta})}(z).
            \label{eq:champ_classique_fourier}
        \end{equation}

        As we saw in section~\ref{sec:introduction}, numerical simulations use this form, and consequently they have to discretise the focal plane. On the other hand, semi-analytic approaches are limited to a few well-behaved azimuth-invariant special cases.         
        In this paper, we will derive another expression for the propagation, free of assumptions on geometric invariance, which creates trouble  of an entirely different kind than the classical nested Fourier transforms of equation~\ref{eq:champ_classique_fourier}.
        
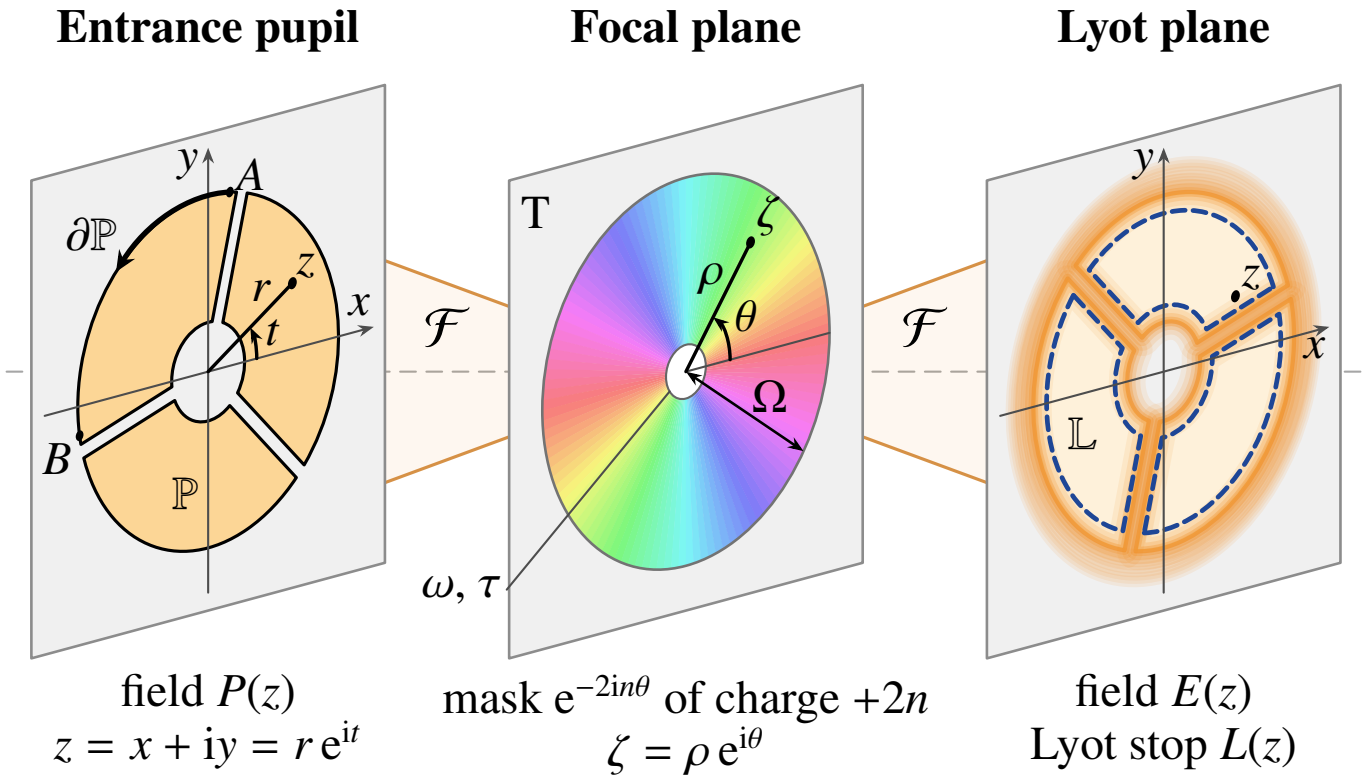
\begin{figure}[!hbt]
            \centering
			\providecommand{\im}{\mathrm{i}}%
\providecommand{\e}[1]{\mathrm{e}^{#1}}%
\providecommand{\Tau}{\mathrm{T}}%
%
% ---------- Textes (à adapter à la langue de l'article) ----------
\providecommand{\lblPupil}{Entrance pupil}%
\providecommand{\lblMask}{Focal plane}%
\providecommand{\lblLyot}{Lyot plane}%
\providecommand{\descPupil}{field $P(z)$\\ $z = x + \im y = r\,\e{\im t}$}%
\providecommand{\descMask}{mask $\e{-2\im n\theta}$ of charge $+2n$\\ $\zeta = \rho\,\e{\im\theta}$}%
\providecommand{\descLyot}{field $E(z)$\\ Lyot stop $L(z)$}%
\providecommand{\propag}{\mathcal{F}}% étiquette des flèches
%
% ---------- Géométrie ----------
\def\vxH{1.60}% demi-côté des plans
\def\vxD{3.20}% distance entre plans
\def\vxRp{1.18}% rayon de la pupille
\def\vxRo{0.33}% rayon de l'obstruction centrale
\def\vxSw{0.05}% demi-largeur des bras
\def\vxLp{1.06}% Lyot stop : rayon extérieur
\def\vxLo{0.44}% Lyot stop : obstruction
\def\vxLw{0.10}% Lyot stop : demi-largeur des bras
\def\vxM{1.30}% rayon du masque focal, Omega
\def\vxEps{0.18}% rayon du défaut central, omega
\def\vxn{1}% n de la charge 2n, pour le dessin de la phase
\def\vxRot{-15}% rotation des bras (75, 195 et 315 degrés : ils évitent les axes)
%
% ---------- Couleurs ----------
\definecolor{planebg}{gray}{0.94}%
\definecolor{pupilcol}{RGB}{252,214,150}%
\definecolor{lightcol}{RGB}{240,140,30}%
\definecolor{stopcol}{RGB}{30,70,150}%
%
% Perspective : axe local x raccourci et incliné, axe local y vertical
\tikzset{%
  inplane/.style={cm={0.74,0.20,0,1,(0,0)}},%
  planeframe/.style={fill=planebg, draw=black!45, line width=0.5pt},%
  axis/.style={black!70, line width=0.4pt, -{Stealth[length=3pt]}},%
  geom/.style={line width=0.65pt, black},%
  sym/.style={font=\small, inner sep=1pt},%
  title/.style={font=\small\bfseries, align=center},%
  desc/.style={font=\small, align=center, inner sep=0pt},%
  fourierlbl/.style={font=\normalsize, inner sep=1pt},%
  beam/.style={fill=lightcol, fill opacity=0.07, draw=none},%
  ray/.style={draw=lightcol!85!black, line width=0.6pt, opacity=0.8},%
}%
%
% Contour d'une pupille annulaire à trois bras (angles 90, 210, 330 degrés avant rotation) :
% #1 rayon extérieur, #2 rayon intérieur, #3 demi-largeur des bras, #4 style du chemin.
\providecommand{\spiderpupil}[4]{%
  \pgfmathsetmacro\dOut{asin(#3/#1)}%
  \pgfmathsetmacro\dIn{asin(#3/#2)}%
  \foreach \a in {90,210,330}{%
    \pgfmathsetmacro\sa{\a+\dOut}\pgfmathsetmacro\sb{\a+120-\dOut}%
    \pgfmathsetmacro\ia{\a+120-\dIn}\pgfmathsetmacro\ib{\a+\dIn}%
    \path[#4] (\sa:#1) arc[start angle=\sa, end angle=\sb, radius=#1]%
      -- (\ia:#2) arc[start angle=\ia, end angle=\ib, radius=#2] -- cycle;%
  }%
}%
%
% Faisceau entre deux plans : #1 abscisse de départ, #2/#3 ordonnées haute/basse au départ,
% #4 abscisse d'arrivée, #5/#6 ordonnées des rayons haut/bas à l'arrivée.
\providecommand{\beamseg}[6]{%
  \fill[beam] (#1,#2) -- (#4,#5) -- (#4,#6) -- (#1,#3) -- cycle;%
  \draw[ray] (#1,#2) -- (#4,#5);%
  \draw[ray] (#1,#3) -- (#4,#6);%
}%
\providecommand{\vortexfigwidth}{\linewidth}%
\resizebox{\vortexfigwidth}{!}{%
\begin{tikzpicture}[line cap=round, line join=round]

% ---------- Axe optique ----------
\draw[black!35, dash pattern=on 3pt off 2pt] (-1.35,0) -- (2*\vxD+1.35,0);

% ---------- Faisceau, derrière les plans ----------
\beamseg{0}{\vxRp}{-\vxRp}{\vxD}{0}{0}
\beamseg{\vxD}{0}{0}{2*\vxD}{-\vxRp}{\vxRp}

% =====================================================================
% 1. Pupille d'entrée : P(z), support P, z = x + i y = r e^{it}, bord orienté
% =====================================================================
\begin{scope}[shift={(0,0)}]
 \begin{scope}[inplane]
  \draw[planeframe] (-\vxH,-\vxH) rectangle (\vxH,\vxH);
  \begin{scope}[rotate=\vxRot]
   \spiderpupil{\vxRp}{\vxRo}{\vxSw}{fill=pupilcol, draw=black, line width=0.6pt}
  \end{scope}
  % axes x et y
  \draw[axis] (-\vxH+0.12,0) -- (\vxH-0.10,0);
  \draw[axis] (0,-\vxH+0.12) -- (0,\vxH-0.10);
  \node[sym, anchor=south east] at (\vxH-0.08,0.03) {$x$};
  \node[sym, anchor=north east] at (-0.03,\vxH-0.06) {$y$};
  % z = r e^{it}
  \coordinate (z) at (30:0.88);
  \draw[geom] (0,0) -- (z);
  \draw[geom, -{Stealth[length=3pt]}] (0.44,0) arc[start angle=0, end angle=30, radius=0.44];
  \fill (z) circle[radius=0.04];
  \node[sym, anchor=south west] at ($(z)+(-0.02,0)$) {$z$};
  \node[sym] at ($(30:0.64)+(120:0.15)$) {$r$};
  \node[sym] at (14:0.60) {$t$};
  % support P
  \node[sym] at (255:0.80) {$\mathbb{P}$};
  % bord orienté : arc AB du secteur en haut à gauche, parcouru avec la pupille à gauche
  \pgfmathsetmacro\aA{\vxRot+90+asin(\vxSw/\vxRp)+3}%
  \pgfmathsetmacro\aB{\vxRot+210-asin(\vxSw/\vxRp)-3}%
  \draw[line width=1.0pt, -{Stealth[length=4pt, width=3.5pt]}] (\aA:\vxRp) arc[start angle=\aA, end angle=0.5*\aA+0.5*\aB, radius=\vxRp];
  \fill (\aA:\vxRp) circle[radius=0.035];
  \fill (\aB:\vxRp) circle[radius=0.035];
  \node[sym, anchor=south west] at (\aA:\vxRp-0.03) {$A$};
  \node[sym, anchor=north east] at (\aB:\vxRp+0.02) {$B$};
  \node[sym, anchor=south east] at (130:\vxRp+0.02) {$\partial\mathbb{P}$};
 \end{scope}
 \node[title, anchor=south] at (0,1.2*\vxH+0.10) {\lblPupil};
 \node[desc, anchor=north] at (0,-1.2*\vxH-0.10) {\descPupil};
\end{scope}

% =====================================================================
% 2. Plan focal : masque vortex e^{-2 i n theta}, zeta = rho e^{i theta}, défaut (rayon omega, transmission tau), masque (rayon Omega, transmission Tau au-delà)
% =====================================================================
\begin{scope}[shift={(\vxD,0)}]
 \begin{scope}[inplane]
  \draw[planeframe] (-\vxH,-\vxH) rectangle (\vxH,\vxH);
  \begin{scope}
   \clip (0,0) circle[radius=\vxM];
   % phase du vortex, codée en teinte (cyclique) : arg = 2 n theta mod 2 pi
   \foreach \a in {0,3,...,357}{%
     \pgfmathsetmacro\h{mod(2*\vxn*(\a+1.5),360)/360}%
     \definecolor{vc}{hsb}{\h,0.50,0.97}%
     \fill[vc] (0,0) -- (\a:1.6) arc[start angle=\a, end angle=\a+3.2, radius=1.6] -- cycle;
   }
  \end{scope}
  \draw[black!55, line width=0.5pt] (0,0) circle[radius=\vxM];
  % défaut central de rayon omega et de transmission tau
  \fill[white] (0,0) circle[radius=\vxEps];
  \draw[black!60, line width=0.4pt] (0,0) circle[radius=\vxEps];
  \draw[black!70, line width=0.4pt] (215:\vxEps) -- (215:1.98);
  \node[sym, anchor=east] at (215:1.98) {$\omega$, $\tau$};
  % rayon Omega du masque
  \draw[black, line width=0.5pt, {Stealth[length=3pt]}-{Stealth[length=3pt]}] (0,0) -- (-35:\vxM);
  \node[sym] at ($(-35:0.80)+(55:0.18)$) {$\Omega$};
  % transmission T (tau majuscule) au-delà du masque
  \node[sym] at (-\vxH+0.24,\vxH-0.26) {$\Tau$};
  % zeta = rho e^{i theta}
  \draw[black!70, line width=0.4pt] (0,0) -- (\vxM,0);
  \coordinate (zeta) at (52:0.95);
  \draw[geom] (0,0) -- (zeta);
  \draw[geom, -{Stealth[length=3pt]}] (0.40,0) arc[start angle=0, end angle=52, radius=0.40];
  \fill (zeta) circle[radius=0.04];
  \node[sym, anchor=south west] at (zeta) {$\zeta$};
  \node[sym] at ($(52:0.60)+(142:0.17)$) {$\rho$};
  \node[sym] at (26:0.60) {$\theta$};
 \end{scope}
 \node[title, anchor=south] at (0,1.2*\vxH+0.10) {\lblMask};
 \node[desc, anchor=north] at (0,-1.2*\vxH-0.10) {\descMask};
\end{scope}

% =====================================================================
% 3. Plan de Lyot : E(z), Lyot stop L(z)
%    Image de la pupille retournée (deux TF directes : P(-z)),
%    lumière diffractée concentrée le long des bords.
% =====================================================================
\begin{scope}[shift={(2*\vxD,0)}]
 \begin{scope}[inplane]
  \draw[planeframe] (-\vxH,-\vxH) rectangle (\vxH,\vxH);
  \begin{scope}[rotate=\vxRot+180]
   \spiderpupil{\vxRp}{\vxRo}{\vxSw}{fill=pupilcol!35, draw=none}
   \foreach \k in {1,...,9}{%
     \draw[lightcol, opacity=0.10, line width=2.2pt] (0,0) circle[radius=\vxRp+0.022*\k];
   }
   \foreach \w/\o in {7pt/0.10, 5pt/0.14, 3.2pt/0.20, 1.8pt/0.30, 0.8pt/0.55}{%
     \spiderpupil{\vxRp}{\vxRo}{\vxSw}{draw=lightcol, opacity=\o, line width=\w}
   }
   \spiderpupil{\vxLp}{\vxLo}{\vxLw}{draw=stopcol, line width=0.9pt, dash pattern=on 2.5pt off 1.5pt}
  \end{scope}
  % axes x et y
  \draw[axis] (-\vxH+0.12,0) -- (\vxH-0.10,0);
  \draw[axis] (0,-\vxH+0.12) -- (0,\vxH-0.10);
  \node[sym, anchor=north east] at (\vxH-0.08,-0.03) {$x$};
  \node[sym, anchor=north east] at (-0.03,\vxH-0.06) {$y$};
  % z
  \coordinate (zL) at (30:0.75);
  \fill (zL) circle[radius=0.04];
  \node[sym, anchor=south west] at (zL) {$z$};
  % Lyot stop : support L (comme le support P de la pupille), fonction L(z) dans la légende
  \node[sym] at (200:0.78) {$\mathbb{L}$};
 \end{scope}
 \node[title, anchor=south] at (0,1.2*\vxH+0.10) {\lblLyot};
 \node[desc, anchor=north] at (0,-1.2*\vxH-0.10) {\descLyot};
\end{scope}

% ---------- Propagations : transformées de Fourier, marquées sur les faisceaux ----------
\node[fourierlbl] at (0.5*\vxD,0.30) {$\propag$};
\node[fourierlbl] at (1.5*\vxD,0.30) {$\propag$};

\end{tikzpicture}%
}
            \caption{Schematic description of the vortex coronagraph with the notation conventions for this article.}
            \label{fig:vortex}
        \end{figure}

        The notations and model are recapitulated on figure~\ref{fig:vortex}.

        In this article we will mainly study monochromatic light at the design wavelength of the vortex. Even though $\zeta$ scales as $1/\lambda$, the phase of an ideal vortex phase mask is purely azimuthal (since $\e{-2\im n\theta}$ does not depend on $\rho$), so the operator is the same for all the wavelengths. Consequently, for an ideal vortex coronagraph, the expressions we will find are true for all the wavelengths, and there is spectral dependency only in the phase of the pupil field $P$. For extended bandwidth, this applies to the vector vortex coronagraph modulo the leakage: one just needs to apply the model with two opposite charges, one for each circular state of polarisation. For the scalar vortex coronagraph, on the other hand, the charge is an integer only at the design wavelength, and one needs a development in integer charges, including odd charges, whose theory is out of the scope of this paper. The non-idealities which we study in section~\ref{sec:taille_finie}, namely the central imperfection and the finiteness of the extension of the mask, are chromatic since their physical sizes are fixed, so $\omega$ and $\Omega$ scale as $1/\lambda$.

    \subsection{The vortex coronagraph as an iterated Ahlfors--Beurling transform}
        Let us write the propagation from the entrance pupil to the Lyot plane as a single integral transform.
        To do that, let us rewrite equation~\ref{eq:champ_classique_fourier} as a function of complex coordinates. Since $\zeta^* = \rho \e{-\im \theta}$, we can rewrite the action of the vortex focal-plane mask, $\e{-\im 2 n \theta}$, as
        \begin{equation}
            \e{-\im 2 n \theta} = \left( \frac{\zeta^*}{|\zeta|} \right)^{2n}.
        \end{equation}
        Consequently, we can rewrite the propagation a bit differently, as 
        \begin{equation}
            \label{eq:champ_E_plan_focal}
            \TFI{E}(\zeta) = \e{-\im2n\theta} \TF{P}(\zeta) = \left( \frac{\zeta^*}{|\zeta|} \right)^{2n} \TF{P}(\zeta) .
        \end{equation}

        The simplest mathematical case is when $2n = 1$, that is, physically, for a charge-one vortex.
        In that case, the electric field just after the vortex mask in the focal plane is exactly  
        \begin{equation}
            \TFI{E}(\zeta) = \e{-\im\theta} \TF{P}(\zeta) = \frac{\zeta^*}{|\zeta|} \TF{P}(\zeta).
        \end{equation}
        This relationship characterises a much-studied object in mathematics called the Riesz transform, which is a multi-dimensional generalisation of the Hilbert transform.  
        Indeed, it is well-known in mathematics (see for example sections 1.2 and 1.3 of \cite{dragivcevic2021analysis} and references therein) that 
        \begin{equation}
            \frac{\zeta^*}{|\zeta|} \TF{P}(\zeta) = \TF{\TR{P}}(\zeta) ,
        \end{equation}
        where the Riesz transform $\TR{P}$ of a function $P$ is the function defined from $\mathbb{C}$ to $\mathbb{C}$ by 
        \begin{equation}
            \TR{P} : z  \mapsto \dfrac{\im}{2\pi}\pviint_\mathbb{C} \dfrac{P(z-z_1)}{z_1\,|z_1|} \dda z_1 ,
        \end{equation}
        where $\pviint$ is Cauchy’s principal value integral.\footnote{The principal value is the standard way to take an integral of the kind $\pvint 1/z \dd z$ by avoiding and cancelling the singularity. It is defined as 
        \begin{equation}
            \pvint = \lim_{\varepsilon \rightarrow 0} \left[ \int^{-\varepsilon} + \int_{\varepsilon} \; \right],
        \end{equation}
        and the definition is analogous if the singularity is some place other than 0. In dimension 2, the zone of exclusion is a disc of radius $\varepsilon$.}
        
        For the case of $2n = 2$, that is, a vortex of charge two, the mathematical operator associated with the multiplication by $\e{-\im 2\theta}$ in the focal plane is called the Ahlfors--Beurling transform.
        
        For a general integer $n\in\mathbb{Z}^*$, the mathematical operator associated with the multiplication by $\e{-\im 2n\theta}$ in the focal plane is called the iterated Ahlfors--Beurling transform. 
        It is defined by (cf.\ section 1.3 in~\cite{dragivcevic2021analysis}) 
        \begin{equation}
        \label{eq:def_AB}
            \mathcal{R}^{2n}\{P\}(z) =  \dfrac{(-1)^n |n|}{\pi} \pviint_\mathbb{C} P(z_1) \dfrac{\left[(z_1 - z)^*\right] ^{n-1}}{(z_1-z)^{n+1}} \dda z_1  ,
        \end{equation}
        and it is characterised by
        \begin{equation}
            \mathcal{R}^{2n}\{P\}(z) = \TFI{\e{-\im 2n \theta}\TF{P}}(z).
        \end{equation}
        Using that for any function $P$, for any $z$, $\TF{\TF{P}}(z) = P(-z)$, the writing of this last equation can be a bit simplified into
        \begin{equation}
        \label{eq:symboleAB}
            \mathcal{R}^{2n}\{P\}(-z) = \TF{\e{-\im 2n \theta}\TF{P}}(z)
        \end{equation}

        Finally, we can remark that 
        \begin{equation}
           \left( \mathcal{R}^{-2n}\{P\} \right)^* = \mathcal{R}^{2n}\{P^*\} .
        \end{equation}
        It is the mathematical symmetry which comes from the obvious physical fact that the vortex coronagraphs of charge $2n$ and of charge $-2n$ have symmetric behaviours.

    \subsection{The general expression for the field in the plane of the Lyot stop}
        Let us summarise the various equations of the previous subsection.
        We know from equation~\ref{eq:champ_classique_fourier} that 
        \begin{equation}
            E(z) =  \TF{\e{-\im2n\theta} \TF{P}}(z).
        \end{equation}
        Then, by injecting the characterisation of the Ahlfors--Beurling transform by its Fourier symbol (equation~\ref{eq:symboleAB}) and the definition of the Ahlfors--Beurling transform (equation~\ref{eq:def_AB}), we get that the electric field in the Lyot plane for a vortex coronagraph of charge $2n$, with a focal-plane phase mask of infinite extension without defect, is given by
        \begin{equation}
            \label{eq:forme_generale}
            E(-z)  =  \dfrac{(-1)^n |n|}{\pi} \pviint_\mathbb{C} P(z_1) \dfrac{\left[(z_1 - z)^*\right] ^{n-1}}{(z_1-z)^{n+1}} \dda z_1  .
        \end{equation}
        This expression has the advantage of directly relating the field in the Lyot plane to the field in the entrance pupil by a single operator which completely avoids the focal plane.

\section{The field in the Lyot plane as a boundary integral}
\label{sec:pupille_sans_aberration}

    \subsection{The field in the Lyot plane as a boundary integral on the edge of the pupil} 
        We can transform equation~\ref{eq:forme_generale}, which is a surface integral over the pupil, into a line integral over the boundary of the pupil, under the condition that the field in the pupil has a very strong regularity. Namely we will require it to be polyanalytic.\footnote{$P$ is said to be polyanalytic if $\partial^{m+1} P / \partial z^{*\,m+1} = 0$ for some natural integer $m$.} This allows us to simplify the integral over the pupil to an integral over the boundary of the pupil. In that case, the field in the Lyot plane will depend only on the shape of the pupil and the values of $P$ and of its derivatives with respect to $z^*$ on the edge of the pupil.
        This will comprise the case of unaberrated pupils, and of pupil fields which are polynomials in $x$ and $y$, but not pupils with aberrations or apodisations in general. This is a classic way to reduce complexity in applied mathematics, where it is called boundary integral equations~\citep{kress2014linear}, and in some areas of physics, where it is called (in a much more liberal use of the word than in optics) the holographic principle~\citep{susskind1995world}.
        
        Using this idea, the appendix~\ref{app:integrale_de_bord} proves that, in the case where $\partial^{m+1} P / \partial z_1^{*\,m+1} = 0$ where $P$ is non-zero (and $\partial \mathbb{P}$ is the union of the boundaries of the segments), we have the following equation for the electric field:
        \begin{align}
        \label{eq:formule_frontiere}
            E(-z) &= \frac{(-1)^n |n|}{2\im \pi} \nonumber\\ 
            &\times \Biggl[ \sum_{\substack{k=0 \\ k \neq -n}}^{m} \frac{1}{k!\,(n+k)} 
                  \times \oint_{\partial \mathbb{P}} \frac{\partial^k P}{\partial z_1^{*\,k}}(z_1, z^*) \, \frac{\left(z_1^* - z^*\right)^{n+k}}{(z_1-z)^{n+1}} \dd z_1 \nonumber\\
                  &\quad + \frac{1}{(-n)!} \oint_{\partial \mathbb{P}} \frac{\partial^{-n} P}{\partial z_1^{*\,-n}}(z_1, z^*)  \times \frac{\log |z_1 - z|^2}{(z_1-z)^{n+1}} \dd z_1 \Biggr] ,
        \end{align}
        where the term with an integral of a logarithm is present only if $m \geq -n$.

        In the rest of this section, we will derive the explicit formulas for a field $P$ polynomial in $z_1$ and $z_1^*$ in the pupil of a segmented telescope whose pupil’s edge can be described by line segments and circular arcs, which is the case of most telescopes, including the architectures currently studied for the Habitable Worlds Observatory~\citep{liu2026early}.

    \subsection{The field in the Lyot plane generated by a pupil whose edge is a line segment}
        Let us use equation~\ref{eq:formule_frontiere} to calculate the field in the Lyot plane generated by a line segment $[AB]$, for $P$ polynomial in $z_1$ and $z_1^*$, and for $n > 0$ (the case $n < 0$ follows by symmetry, cf.\ appendix~\ref{ann:segment}). The calculation performed in appendix~\ref{ann:segment} shows that
        \begin{equation}
        \label{eq:segment}
            E(-z) = \frac{(-1)^n |n|}{2\im \pi} \sum_{k=0}^{m} \sum_{a} \frac{1}{k!\,(n+k)\,a!} \frac{\partial^{a+k} P}{\partial z_1^{a} \, \partial z_1^{*\,k}}(z, z^*) \, I_{a,k} ,
        \end{equation}
        where $a$ runs from $0$ to the degree of $P$ in $z_1$, and $I_{a,k} = \int_{[AB]} (z_1^* - z^*)^{n+k} / (z_1 - z)^{n+1-a} \dd z_1$ is given in closed form by equation~\ref{eq:segment_Iak}.

\begin{figure*}[!hbt]
            \centering
            \includegraphics[width=\textwidth]{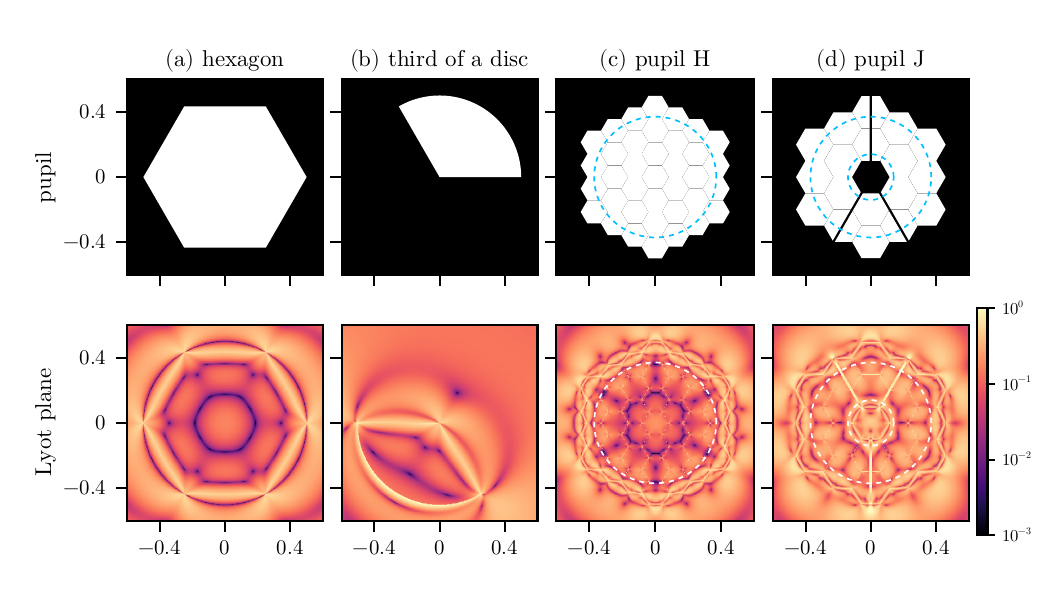}
            \caption{$|E|$ for an ideal charge-6 vortex computed with the analytic expressions of section~\ref{sec:pupille_sans_aberration}. 
            Top: entrance pupils. Bottom: $|E(z)|$ in the Lyot plane. Units of length normalised by the diameter $D$ of each pupil. The Lyot stops are represented as dashed circles.
             (a) A regular hexagon. 
             (b) A disc sector. 
            (c) Pupil H, loosely inspired by the off-axis architectures studied for the Habitable Worlds Observatory~\citep{feinberg2026habitable}. 
            (d) Pupil J, loosely inspired by JWST~\citep{mcelwain2023james}.}
            \label{fig:formes}
        \end{figure*}

        By extension, we have found the electric field in the Lyot plane for any entrance pupil whose edge is made of line segments, such as a hexagon: it is just the sum of the field given by equation~\ref{eq:segment} over all the segments that make the edge of the pupil. We will look at it in the case of a piston and tip-tilt over a segment in section~\ref{sec:cophasage}.
        Equation~\ref{eq:formule_frontiere} is linear in $P$ and applies to each segment separately, so it can also be applied to any field that is polynomial on each cell of a partition of the pupil into polygons, such as a field interpolated by a polynomial on each triangle of a mesh, or a pixelated pupil, where each pixel is a square on which $P$ is constant. The cost then grows with the number of edges, so that this route is mostly of interest when exactness near the edges matters more than speed.
        Figure~\ref{fig:formes}~(a) shows the field for a hexagonal pupil and a vortex of charge 6.

    \subsection{The field in the Lyot plane generated by a pupil whose edge is a circular arc}
        Now that we found a closed-form expression for any pupil whose edge is made of line segments, let us use equation~\ref{eq:formule_frontiere} to calculate the field in the Lyot plane generated by a circular arc $\overset{\frown}{AB}$.
        By combining it with equation~\ref{eq:segment} (the one for line segments), it will give us the field for most real-life telescope pupils.

        The calculation performed in appendix~\ref{ann:arc} shows that the field is again given by equation~\ref{eq:segment}, where now 
        \begin{equation}
            I_{a,k} = \int_{\overset{\frown}{AB}} (z_1^* - z^*)^{n+k} / (z_1 - z)^{n+1-a} \dd z_1
        \end{equation} is given in closed form by equation~\ref{eq:arcs_de_cercle} for $a \leq n$, and by equation~\ref{eq:arc_sans_pole} for $a > n$.

        Equation~\ref{eq:arcs_de_cercle} contains an artefactual singularity for $z$ near the centre $c$ of the disc. I give in equation~\ref{eq:arc_stable} a stable formula for the case $|z - c| < R$ where we evaluate the field inside the disc, provided that the special function $\Psi$ that it involves is evaluated through its power series for small arguments (see appendix~\ref{ann:arc}).

        I also check in appendix~\ref{ann:validation_pupille_circulaire} that the formula, when applied to the case of an unobstructed circular pupil yields the results already obtained by \cite{carlotti2009phase} and \cite{fogarty2017polynomial}.    

        Figure~\ref{fig:formes}~(b) shows the field for a disc sector of angular extension $2\pi/3$, whose edge is made of two line segments and a circular arc, and figure~\ref{fig:formes}~(c) and~(d) for two segmented pupils.

    \subsection{A possible strategy for a pupil edge describable by a polynomial function}
        In the case of an edge describable by a polynomial function, the integrand of equation~\ref{eq:formule_frontiere} becomes a rational function on the edge, so a decomposition into simple elements will yield a closed-form expression; but this expression is numerically unstable near some poles, just like equation~\ref{eq:arcs_de_cercle} becomes unstable near the centre of a circular arc. I postpone this calculation to future work, if it has an actual use.
\let\SavedFloatBarrier\FloatBarrier\let\FloatBarrier\relax
\section{Analytic expressions for fine cophasing, low-order aberrations, and the geometry of the pupil}
\let\FloatBarrier\SavedFloatBarrier

\label{sec:cophasage}
    \subsection{Pistons on subapertures}
        Now that we have earned through much calculation some general analytic expressions in the previous section, let us apply those to the pistons on the pupil.
        \subsubsection{Pistons on segments with straight edges}
        
            For a vortex of charge $2n$ with $n > 0$, a piston of phase $\varphi$ in the subaperture, where the edge of the subaperture is travelled from $A$ to $B$ with the pupil on the left,
            equation~\ref{eq:segment} becomes
            \begin{align}
            \label{eq:segment_piston}
                E(-z) &= \frac{(-1)^n}{2\im\pi} \, \e{\im\varphi} \Biggl\{ b(z_A, z_B)^{n} \log \frac{z_B - z}{z_A - z} \nonumber\\
                      &\quad - \sum_{j=0}^{n-1} \frac{b(z_A, z_B)^{j}}{n-j} \Bigl[ b(z, z_B)^{n-j} - b(z, z_A)^{n-j} \Bigr] \Biggr\} ,
            \end{align}
            with
            \begin{equation}
                b(z_X, z_Y) = \frac{z_Y^* - z_X^*}{z_Y - z_X} = \e{-2\im t_{XY}}
            \end{equation}
            (with $t_{XY}$ defined by $z_Y - z_X = r_{XY} \, \e{\im t_{XY}}$).
            For $n < 0$, the symmetry $\bigl( \mathcal{R}^{-2n}\{P\} \bigr)^* = \mathcal{R}^{2n}\{P^*\}$ gives the field as the complex conjugate of the field for the charge $-2n$ and the piston $-\varphi$; the same holds for all the formulas of this subsection.
    
            If the subaperture is a polygon, it is closed, so the terms of $j=0$ telescope, and we are left with
            \begin{align}
            \label{eq:polygone}
                E(-z) &= \frac{(-1)^n}{2\im\pi} \, \e{\im\varphi} \sum_{l=1}^{N} \Biggl\{ b(z_l, z_{l+1})^{n} \log \frac{z_{l+1} - z}{z_l - z} \nonumber\\
                      &\quad - \sum_{j=1}^{n-1} \frac{b(z_l, z_{l+1})^{j}}{n-j} \Bigl[ b(z, z_{l+1})^{n-j} - b(z, z_l)^{n-j} \Bigr] \Biggr\} ,
            \end{align}
            where $z_1, \dots, z_N$ are the vertices of the polygon in the anticlockwise order and $z_{N+1} = z_1$.
    
            These expressions depend on the orientation of the polygon through $b = \e{-2\im t}$: rotating the polygon by an angle $\alpha$ multiplies each $b(z_l, z_{l+1})$ by $\e{-2\im\alpha}$.\footnote{In the case of the unaberrated charge 2, equation~\ref{eq:polygone} is known in equation~4.122 of~\cite{astala2009elliptic}.} 

        \subsubsection{Pistons on segments with circular arcs on the edge}
            For a vortex of charge $2n$ with $n > 0$ and a piston of phase $\varphi$ on a subaperture, the contribution of a circular arc $\overset{\frown}{AB}$ of centre $c$ and radius $R$, travelled from $A$ to $B$ with the pupil on the left, is given by equations~\ref{eq:arcs_de_cercle} and~\ref{eq:arc_stable} with $a = k = 0$:
            \begin{align}
            \label{eq:arc_piston}
                E(-z) &= \frac{(-1)^n}{2\im\pi} \, \e{\im\varphi} \left[ \frac{(z - c)^*}{z - c} \right]^{n} \sum_{j=0}^{n} \binom{n}{j} \left( \frac{R}{|z - c|} \right)^{2j} \nonumber\\
                      &\quad \times \Biggl\{ (-1)^{j+1} \binom{n+j-1}{n} \mathop{\log}\limits_{A \to B} \frac{(z_B - c) (z_A - z)}{(z_A - c) (z_B - z)} \nonumber\\
                      &\quad + \sum_{\substack{l=0 \\ l \neq n}}^{n+j-1} \binom{n+j-1}{l} \frac{(-1)^{n+j+l+1}}{n-l} \nonumber\\
                      &\qquad \times \Biggl[ \biggl( \frac{z_B - c}{z_B - z} \biggr)^{n-l} - \biggl( \frac{z_A - c}{z_A - z} \biggr)^{n-l} \Biggr] \Biggr\} ,
            \end{align}
            and, in a numerically stable form for $|z - c| < R$,
            \begin{align}
            \label{eq:arc_piston_stable}
                E(-z) &= \frac{1}{2\im\pi} \, \e{\im\varphi} \sum_{j=0}^{n} \binom{n}{j} (-1)^{j+1} R^{2j} \bigl[ (z - c)^* \bigr]^{n-j} \nonumber\\
                      &\quad \times \Biggl[ \frac{1}{(z_B - c)^{n+j}} \Psi_{n-1+j,\,n}\biggl( \frac{z - c}{z_B - c} \biggr) \nonumber\\
                      &\qquad - \frac{1}{(z_A - c)^{n+j}} \Psi_{n-1+j,\,n}\biggl( \frac{z - c}{z_A - c} \biggr) \Biggr] ,
            \end{align}
            where $\Psi$ is defined in appendix~\ref{ann:arc}.

        Figure~\ref{fig:piston_tiptilt}~(a) shows the field $E_s$ generated by the segment at the upper right of pupil H alone, i.e. the sensitivity $\partial E / \partial \varphi_s$ of the field in the Lyot plane to the piston of this segment (see section~\ref{sec:cophasage_fin}).

        \begin{figure}[!hbt]
            \centering
            \includegraphics[width=\columnwidth]{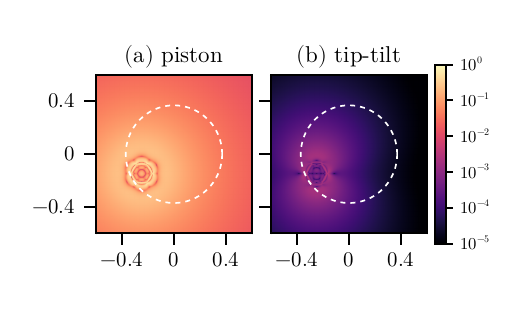}
                        \caption{Influence of the segment at the upper right of pupil H (figure~\ref{fig:formes}~c) on the field in the Lyot plane for an ideal charge-6 vortex. Lengths are in units of the diameter $D$ of the pupil. The Lyot stop is represented as a dashed circle.
                        (a) $|\partial E / \partial \varphi_s|$ for a piston of the segment. 
                        (b) $|\partial E / \partial \alpha| \times 0.1$~rad$/D$ for a tip-tilt of the segment around its centre.}
            \label{fig:piston_tiptilt}
        \end{figure}
        
    \subsection{Tip-tilt and small low-order aberrations}
        For the case of the tip-tilt, or more generally of low-order aberrations, the method is almost directly applicable.
        As usual in coronagraphy, we suppose that we have very small aberrations compared to one radian, so we can perform an expansion of the kind
        \begin{equation}
            \e{\im \phi} = 1 + \im \phi - \frac{\phi^2}{2} + \sum_{k=3}^\infty \im^k \frac{\phi^k}{k!} .
        \end{equation}
        For the tip-tilt, we just have to take $\phi = \alpha x_1 + \beta y_1$, which can be written, with $\gamma = \alpha + \im \beta$,
        \begin{equation}
            \phi(z_1, z_1^*) = \frac{\gamma^* z_1 + \gamma z_1^*}{2} .
        \end{equation}
        At first order in $\phi$, $P = 1 + \im \phi$ is a polynomial in $z_1$ and $z_1^*$ with $m = 1$, so for $n > 0$ only three terms remain in equation~\ref{eq:segment}, which holds for line segments and circular arcs alike:
        \begin{align}
            E(-z) &= \frac{(-1)^n}{2\im\pi} \biggl[ \bigl( 1 + \im \phi(z, z^*) \bigr) I_{0,0} + \frac{\im \gamma^*}{2} \, I_{1,0} + \frac{n}{n+1} \, \frac{\im \gamma}{2} \, I_{0,1} \biggr] ,
        \end{align}
        where $I_{0,0}$, $I_{1,0}$ and $I_{0,1}$ are given by equation~\ref{eq:segment_Iak} for a line segment, and by equations~\ref{eq:arcs_de_cercle}, \ref{eq:arc_stable} and~\ref{eq:arc_sans_pole} for a circular arc.
        The first term is the field without aberration, multiplied by $1 + \im \phi(z, z^*)$, the phase of the tip-tilt taken at the point $z$ of the pupil (conjugate of $-z$ in the Lyot plane); the two other terms are the actual contribution of the tip-tilt.
        This holds both for the tip-tilt of a single segment, by taking $\phi$ only on its subaperture together with its piston, and for the tip-tilt of the whole pupil, that is to say a pointing error.

        On a circular pupil, a vortex of charge 4 or more rejects the tip-tilt at first order in its amplitude~\citep{ruane2014zernike,ruane2018vortex, orban2024vortex, trzaska2026zernike}, so that the second order in $\phi$ can be the leading term in the Lyot stop. It remains within our class of pupil functions: with $P = 1 + \im \phi - \phi^2/2$, we have $m = 2$, and
        \begin{align}
            E(-z) &= \frac{(-1)^n}{2\im\pi} \biggl[ \Bigl( 1 + \im \phi - \frac{\phi^2}{2} \Bigr) I_{0,0} + \frac{\gamma^*}{2} (\im - \phi) \, I_{1,0} \nonumber\\
                  &\qquad + \frac{n}{n+1} \, \frac{\gamma}{2} (\im - \phi) \, I_{0,1} - \frac{\gamma^{*\,2}}{8} \, I_{2,0} \nonumber\\
                  &\qquad - \frac{n}{n+1} \, \frac{|\gamma|^2}{4} \, I_{1,1} - \frac{n}{n+2} \, \frac{\gamma^2}{8} \, I_{0,2} \biggr] ,
        \end{align}
        where $\phi$ is taken at $(z, z^*)$.

        The other low-order aberrations, such as defocus and astigmatism, are polynomials of degree 2 in $x_1$ and $y_1$, so the same method applies directly: at order $K$ of the expansion of $\e{\im \phi}$, an aberration of degree $d$ gives a polynomial $P$ with $m = K d$, and equation~\ref{eq:segment} gives the field in closed form for line segments and for circular arcs.
        
        On a circular pupil, a vortex of charge $2n$ sends the light of a Zernike polynomial $Z_p^q$ entirely outside of the pupil, at first order, as long as $p + |q| < 2n$ (see  \cite{ruane2018vortex} and \cite{trzaska2026zernike} for a circular pupil). For this reason, the tip-tilt, $p = |q| = 1$, is rejected as soon as $2n \geq 4$. On a non-circular pupil, this is not true (figure~\ref{fig:formes}). Since Zernike polynomials are polynomials in $x_1$ and $y_1$, equation~\ref{eq:segment} gives their field at first order on any pupil whose edge is made of line segments and circular arcs.

        Figure~\ref{fig:piston_tiptilt}~(b) shows the field generated by a small tip-tilt on the same segment. The field is almost zero inside the zone conjugated to the segment, which is expected because the segment is nearly a circular pupil, so it rejects the tip-tilt. Outside, it decreases faster than the field of the piston, because the tip-tilt is zero-mean.
        
    \subsection{Application to fine cophasing}
    \label{sec:cophasage_fin}
        Let us now consider a segmented pupil, with a piston $\varphi_s$ on each segment $s$. Since equation~\ref{eq:formule_frontiere} is linear in $P$, the field in the Lyot plane is
        \begin{equation}
            E(-z) = \sum_{s} \e{\im \varphi_s} E_s(-z) ,
        \end{equation}
        with $E_s$ the field generated by the segment $s$ alone without aberration. It is given by equations~\ref{eq:polygone}, \ref{eq:arc_piston} and~\ref{eq:arc_piston_stable}. This holds whatever the amplitude of the pistons.
        
        For small pistons, at first order in $\varphi_s$,
        \begin{equation}
            E(-z) = E_0(-z) + \im \sum_{s} \varphi_s E_s(-z) ,
        \end{equation}
        where $E_0 = \sum_s E_s$ is the field of the cophased pupil. The sensitivity of the field in the Lyot plane to the piston of each segment, $\partial E / \partial \varphi_s = \im E_s$, is thus known in closed form, without any simulation. The tip-tilts of the segments add, at the same order, the terms of the previous subsection, with $\phi$ restricted to each segment.

        After the Lyot stop $L$, of support $\mathbb{L}$, the field in the detector plane is $\TF{L E}$. At second order in the pistons, the intensity integrated over a region $\Xi$ of the detector plane (typically the dark hole) is then\footnote{Here, the fields $E_s$ in the Lyot plane are exact; only the last Fourier transform, from the Lyot plane to the detector plane, remains to be computed, numerically or even analytically for simple Lyot stops.} a quadratic form,
        \begin{align}
            & \iint_\Xi \bigl| \TF{L E} \bigr|^2 \dda \zeta = \iint_\Xi \bigl| \TF{L E_0} \bigr|^2 \dda \zeta \nonumber\\
                &\quad - 2 \sum_s \varphi_s \iint_\Xi \operatorname{Im} \Bigl( \TF{L E_0}^* \, \TF{L E_s} \Bigr) \dda \zeta \nonumber\\
                &\quad - \sum_s \varphi_s^2 \iint_\Xi \operatorname{Re} \Bigl( \TF{L E_0}^* \, \TF{L E_s} \Bigr) \dda \zeta \nonumber\\
                &\quad + \sum_{s, s'} \varphi_s \varphi_{s'} \iint_\Xi \operatorname{Re} \Bigl( \TF{L E_s}^* \, \TF{L E_{s'}} \Bigr) \dda \zeta .
        \end{align}
        When the field of the cophased pupil is negligible in $\Xi$, only the last term remains: it is the matrix used by PASTIS~\citep{leboulleux2018pair}, which is now built from simulations in the semi-analytical method~\citep{laginja2021analytical}. 
        For the vortex coronagraph on a segmented pupil, \cite{ruane2017performance} estimated the leakage due to segment pistons and tip-tilts by Monte Carlo simulations.

    \subsection{Sensitivity to the geometry of the pupil, fine spiders and gaps between segments}
        We have formulas given by equations~\ref{eq:segment_Iak}, \ref{eq:arcs_de_cercle}, \ref{eq:arc_stable} and~\ref{eq:arc_sans_pole} as explicit functions of the ends $z_A$ and $z_B$ of the edges in the case of a line segment, or of the centre $c$ and of the radius $R$ in the case of a circular arc.
        So the variation of the electric field with the geometry of the pupil is obtained by just differentiating the equations. 
        
        For a line segment, since $b(z_A, z_B)$ depends on both $z_B$ and $z_B^*$, a small displacement $\delta z_B$ of the point $B$ gives
        \begin{equation}
            \delta E = \frac{\partial E}{\partial z_B} \, \delta z_B + \frac{\partial E}{\partial z_B^*} \, \delta z_B^* ,
        \end{equation}
        with, for instance,
        \begin{equation}
            \frac{\partial b(z_A, z_B)}{\partial z_B} = -\frac{b(z_A, z_B)}{z_B - z_A} , \qquad \frac{\partial b(z_A, z_B)}{\partial z_B^*} = \frac{1}{z_B - z_A} .
        \end{equation}
        For a polygon, moving the vertex $z_l$ acts on the two edges which end at $z_l$.

        For a circular arc, the natural parameters are its centre $c$, its radius $R$ and the angles $\theta_A$ and $\theta_B$ of its ends, with $z_A = c + R \, \e{\im \theta_A}$ and $z_B = c + R \, \e{\im \theta_B}$; one differentiates with respect to $c$, $c^*$, $R$, $\theta_A$ and $\theta_B$, through these relations. In the stable form, equation~\ref{eq:arc_stable}, differentiating under the integral sign gives
        \begin{equation}
            \frac{\mathrm{d} \Psi_{p,n}}{\mathrm{d} w}(w) = \int_0^1 \frac{(n+1) \, w_7^{\,p+1}}{(1 - w\, w_7)^{n+2}} \dd w_7 = (n+1) \, \Psi_{p+1,\,n+1}(w) ,
        \end{equation}
        and the derivative of $\mathop{\log}\limits_{A \to B}$ with respect to the position of an end is the derivative of the usual logarithm.

        As for a fine spider, or a gap between two segments, it is a rectangle, whose field is given exactly by equation~\ref{eq:polygone}. The light that the gaps send into the Lyot plane had already been estimated for a Lyot coronagraph by \citet{sivaramakrishnan2005lyot}.
        
        You can see the leakage due to fine structures on figure~\ref{fig:formes}~(c) and~(d).

	\subsection{On-axis light leakage when the order of symmetry of the pupil divides the charge of the vortex}
    \label{sec:symetrie}
        Let us suppose that the whole system, that is to say the pupil with its gaps and spiders, the apodisation, and the Lyot stop $L$, is invariant under the rotation of angle $\alpha = 2\pi/N$, for some natural integer $N$. For a regular polygon, $N$ is its number of sides: it is the order of the group of rotations of the pupil.
        Using the change of variable $z_1 = \e{\im\alpha} u$ in equation~\ref{eq:forme_generale}, the factor $\bigl[ (z_1 - z)^* \bigr]^{n-1} / (z_1 - z)^{n+1}$ gives
        \begin{equation}
            E\bigl( \e{\im\alpha} z \bigr) = \e{-2\im n \alpha} \, E(z) .
        \end{equation}

        The field on the axis of the detector plane is $\iint L(z) E(z) \dda z$. 
        Using the change of variable $z = \e{\im\alpha} u$, since $L$ is invariant under the rotation,
        \begin{align}
            \iint L(z) E(z) \dda z &= \iint L\bigl( \e{\im\alpha} u \bigr) E\bigl( \e{\im\alpha} u \bigr) \dda u \nonumber\\
                &= \e{-2\im n \alpha} \iint L(u) E(u) \dda u ,
        \end{align}
        so 
        \begin{equation}
            \bigl( 1 - \e{-2\im n \alpha} \bigr) \iint L E = 0.
        \end{equation}
        
        Consequently, the field on the axis is zero, unless $\e{-2\im n \alpha} = 1$, that is to say unless the charge $2n$ is a multiple of $N$. 
       
        Near the axis, at first order in the coordinate $\zeta$ of the detector plane, since $z \cdot \zeta = (z \zeta^* + z^* \zeta)/2$,
        \begin{align}
            \TF{L E}(\zeta) &= \iint L E \dda z - \im \pi \zeta^* \iint L(z) E(z) \, z \dda z \nonumber\\
                &\quad - \im \pi \zeta \iint L(z) E(z) \, z^* \dda z + O\bigl( |\zeta|^2 \bigr) .
        \end{align}
        The same change of variable gives
        \begin{align}
            \iint L(z) E(z) \, z \dda z &= \e{-\im (2n-1) \alpha} \iint L(u) E(u) \, u \dda u , \\
            \iint L(z) E(z) \, z^* \dda z &= \e{-\im (2n+1) \alpha} \iint L(u) E(u) \, u^* \dda u ,
        \end{align}
        so that the first moment is zero unless $N$ divides $2n - 1$, and the second moment is zero unless $N$ divides $2n + 1$. 
        
        When both vanish together with the field on the axis, $\TF{L E}(\zeta) = O\bigl( |\zeta|^2 \bigr)$, and the intensity near the axis of the detector plane grows as $|\zeta|^4$.

        For a segmented pupil whose segments can be grouped into sets of $N$ segments that the rotation maps onto one another, the same argument applies at first order in the pistons of equation~\ref{eq:segment_piston}: if the segments of such a set are numbered anticlockwise by $k = 0, \dots, N-1$, and their pistons are decomposed into harmonics $\varphi_k \propto \e{2\im\pi j k / N}$, only the harmonics such that $j \equiv 2n$ modulo $N$ create a field on the axis; for real pistons, those are the harmonics $j \equiv \pm 2n$ modulo $N$. A segment that the rotation leaves in place, such as a central segment, behaves as the harmonic $j = 0$: its piston creates a field on the axis only if $N$ divides $2n$.
        For instance, for a regular hexagonal pupil, the vortices of charge 2 and 4 cancel the star on the axis, whereas for the vortex of charge 6 the symmetry no longer forces this cancellation. 

\begin{figure}[!hbt]
            \centering
            \includegraphics[width=\columnwidth]{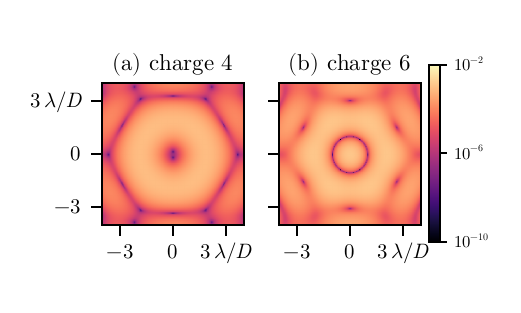}
            \caption{On-axis leakage vs divisibility of the charge of the vortex by the order of the symmetry. Both panels display the normalised intensity in the detector plane near the optical axis, for pupil H (invariant under the rotations of order 6) with a circular Lyot stop of radius $0.37\,D$ (figure~\ref{fig:formes}~c).
            (a) vortex of charge 4
            (b) vortex of charge 6  }
            \label{fig:symetrie}
        \end{figure}

        Figure~\ref{fig:symetrie} and table~\ref{tab:symetrie} illustrate this rule for pupil H, which is symmetric of order 6, with a circular Lyot stop. The on-axis intensity is computed entirely analytically using Plancherel’s theorem. It vanishes (up to the machine precision) for all charges, except the multiples of 6.

        \begin{table}[!htb]
            \centering
            \setlength{\tabcolsep}{3pt}
            \begin{tabular}{lcccccc}
                Charge  & 2 & 4 & 6 & 8 & 10 & 12 \\
                Intensity & $3\,10^{-32}$ & $3\,10^{-32}$ & $1\,10^{-3}$ & $2\,10^{-30}$ & $4\,10^{-29}$ & $2\,10^{-5}$ 
            \end{tabular}
            \caption{Normalised intensity on-axis in the detector plane, for pupil H (invariant under the rotations of order 6) with a circular Lyot stop of radius $0.37\,D$, computed with an entirely analytic formula.}
            \label{tab:symetrie}
        \end{table}
        
\section{From the iterated Ahlfors--Beurling transform to a more realistic model}
\label{sec:taille_finie}
    \subsection{The central imperfection}
        \subsubsection{The field generated by a central imperfection}
            For technological reasons, real vortex phase masks have a central imperfection~\citep{mawet2009optical, landman2026suppppress}. Let us model this central imperfection by a disc of radius $\omega$ at the centre of the focal plane. The disc lets the light go through with a transmittance $\tau$ that has no vortex phase. In practice, $\tau = 1$, or $\tau = 0$ when the central imperfection is covered by an opaque disc, as is common~\citep{mawet2009optical, ruane2020experimental, desai2026model}.

            The non-ideal focal-plane mask including the central imperfection can be described as\footnote{This is just the classic decomposition of the focal plane in two parts: a very small disc at the centre and the rest of the plane, just like for the Lyot or the Roddier \& Roddier phase mask coronagraphs.}
            \begin{align}
                \mathcal{M}(\rho,\theta) &=   \tau  \mathbf{1}_{\rho < \omega}  + \e{-\im 2n\theta} \mathbf{1}_{\rho \geq \omega} \\
                    & =  \tau  \mathbf{1}_{\rho < \omega} +  \e{-\im 2n\theta} - \e{-\im 2n\theta}  \mathbf{1}_{\rho < \omega} ,
            \end{align}
            where $\mathbf{1}_{D}$ is the indicator function of $D$.

            Let us go back to equation~\ref{eq:champ_classique_fourier} in order to write the field $E$ in the Lyot plane
            \begin{align}
                E(z) & = \TF{\mathcal{M}(\zeta)  \TF{P}(\zeta)}(z) \\
                    &= \iint_\mathbb{C} \mathcal{M}(\rho, \theta)  \TF{P}(\zeta) \, \e{-\im 2\pi z \cdot \zeta} \dda \zeta \\
                    &= \iint_\mathbb{C} \left[  \tau  \mathbf{1}_{\rho < \omega} +  \e{-\im 2n\theta} - \e{-\im 2n\theta}  \mathbf{1}_{\rho < \omega} \right] \TF{P}(\zeta)  \e{-\im 2\pi z \cdot \zeta} \dda \zeta \\
                    &= \tau \, E_0^{\omega}(z) + E_{2n}^{\infty}(z) - E_{2n}^{\omega}(z),
            \end{align}
            where
            \begin{equation}
                E_{2n}^{\omega}(z) = \iint_{\rho < \omega}  \e{-\im 2n\theta}  \TF{P}(\zeta)  \e{-\im 2\pi z \cdot \zeta} \dda \zeta
            \end{equation}
            is the field created by a vortex phase mask of charge $2n$ but of focal plane radius only $\omega$. The case $\omega = \infty$ is the field in the Lyot plane created by a perfect vortex phase mask of charge $2n$ which we have studied in the previous sections, and $n = 0$ when there is no vortex.

            By writing $\TF{P}$ explicitly, $E_{2n}^{\omega}$ is a convolution of the pupil,
            \begin{equation}
            \label{eq:convolution}
                E_{2n}^{\omega}(z) = \iint_\mathbb{P} P(z_1) \, K_{2n}^{\omega}(z_1 + z) \dda z_1 ,
            \end{equation}
            with the Fourier transform of the vortex phase mask of radius $\omega$,
            \begin{equation}
                K_{2n}^{\omega}(w) = \iint_{\rho < \omega} \e{-\im 2n\theta} \, \e{-\im 2\pi w \cdot \zeta} \dda \zeta .
            \end{equation}
            For $\omega = \infty$ and $n \geq 1$, $K_{2n}^{\infty}(w) = (-1)^n n \, w^{*\,n-1} / (\pi \, w^{n+1})$ is the kernel of equation~\ref{eq:forme_generale}, in the sense of the principal value.

            We now just need to express $E_{2n}^{\omega}$. In appendix~\ref{ann:occultation}, you can see that
            \begin{align}
            \label{eq:occultation}
                E_{2n}^{\omega}(z) &= 2\pi (-1)^n \sum_{k=0}^{+\infty} \frac{(-1)^k \, \pi^{2n+2k} \, \omega^{2n+2k+2}}{k! \, (2n+k)! \, (2n+2k+2)} \nonumber\\
                    &\quad \times \iint_\mathbb{P} P(z_1) \, (z_1 + z)^k \, \bigl[ (z_1 + z)^* \bigr]^{2n+k} \dda z_1 ,
            \end{align}
            where the integral
            \begin{equation}
                 \iint_\mathbb{P} P(z_1) \, (z_1 + z)^k \, \bigl[ (z_1 + z)^* \bigr]^{2n+k} \dda z_1
            \end{equation}
            is given in closed form, for $P$ polynomial and a pupil whose edge is made of line segments and circular arcs, by equations~\ref{eq:defaut_central_segment} and~\ref{eq:defaut_central_arc}.

        \subsubsection{Transparent vs opaque central imperfection}
            Let us go back to equation~\ref{eq:occultation}. For a transparent imperfection $\tau = 1$, so the leak $\tau \, E_0^{\omega} - E_{2n}^{\omega}$ is dominated by $\tau \, E_0^{\omega}$, which is given by equation~\ref{eq:occultation} with $n = 0$:
            \begin{equation}
                E_0^{\omega}(z) = 2\pi \sum_{k=0}^{+\infty} \frac{(-1)^k \, \pi^{2k} \, \omega^{2k+2}}{(k!)^2 \, (2k+2)} \iint_\mathbb{P} P(z_1) \, |z_1 + z|^{2k} \dda z_1 .
            \end{equation}
            In it, the term of index $k$ in the sum scales with $\omega$ as $\omega^{2k+2}$. For a very small imperfection, $\omega \to 0$ so the sum is dominated by the term for $k = 0$:
            \begin{equation}
                E_0^{\omega}(z) = \pi \omega^2 \iint_\mathbb{P} P(z_1) \dda z_1 + O\bigl( \omega^4 \bigr) .
            \end{equation}

            Conclusion: the intensity of the leak for a transparent imperfection of radius $\omega$ scales as $\omega^4$, which is the result found numerically by \citet{nersisyan2013improving}, see also \citet{landman2026suppppress}.

            On the contrary, with an opaque disc, $\tau = 0$, so the leak is $- E_{2n}^{\omega}$. In equation~\ref{eq:occultation}, the term of index $k$ in the sum scales as $\omega^{2n+2k+2}$, so that
            \begin{align}
                E_{2n}^{\omega}(z) &= \frac{2\pi \, (-1)^n \, \pi^{2n} \, \omega^{2n+2}}{(2n)! \, (2n+2)} \iint_\mathbb{P} P(z_1) \, \bigl[ (z_1 + z)^* \bigr]^{2n} \dda z_1 \nonumber\\
                    &\quad + O\bigl( \omega^{2n+4} \bigr) \nonumber\\
                    &= \frac{(-1)^n \, \pi^{2n+1} \, \omega^{2n+2}}{(2n)! \, (n+1)} \iint_\mathbb{P} P(z_1) \, \bigl[ (z_1 + z)^* \bigr]^{2n} \dda z_1 \nonumber\\
                    &\quad + O\bigl( \omega^{2n+4} \bigr) .
            \end{align}

\begin{figure}[!hbt]
                \centering
                \includegraphics[width=\columnwidth]{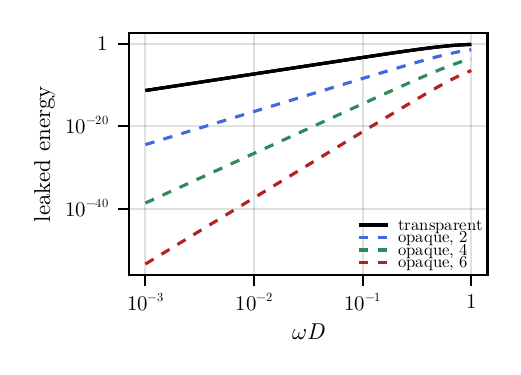}
                \caption{Energy leaked into a circular Lyot stop of radius $0.45\,D$ by a central imperfection of radius $\omega$, relative to the energy in the pupil, for a circular pupil of diameter $D$. Solid: transparent imperfection ($\tau = 1$), for which the curves of the charges 2, 4 and 6 are superimposed; dashed: opaque imperfection ($\tau = 0$).}
                \label{fig:defaut}
            \end{figure}

            Then, $2n$ powers of $\zeta$ have to compensate the phase of the vortex, so the leaked field scales as $\omega^{2n+2}$, and the leaked intensity as $\omega^{4n+4}$, against $\omega^4$ for a transparent imperfection. Figure~\ref{fig:defaut} shows that, for a circular pupil, the energy leaked into the Lyot stop, computed with equation~\ref{eq:occultation}, indeed scales as $\omega^4$ for a transparent imperfection, whatever the charge, and as $\omega^{4n+4}$ for an opaque one.
            This sanity check confirms that the analytic expressions recover the efficiency of hiding the central imperfection with an opaque disc~\citep{mawet2009optical, nersisyan2013improving, ruane2020experimental, desai2026model}.

            In monochromatic light, a vortex mask with a central phase dimple $\varphi$~\citep{desai2023achromatizing, desai2026model} gives
            \begin{equation}
                E(z) = E_{2n}^{\infty}(z) + \bigl( \e{\im\varphi} - 1 \bigr) \, E_{2n}^{\omega}(z) .
            \end{equation}

            Conclusion: we have found the equations to simulate a circular central imperfection of a vortex phase mask without sampling the focal plane.
            The field for a perfect vortex phase mask $E_{2n}^{\infty}$ is given by the formulas of section~\ref{sec:pupille_sans_aberration}, and the corrections $E_0^{\omega}$ and $E_{2n}^{\omega}$ are given by equations~\ref{eq:occultation} and~\ref{eq:moments}.

    \begin{figure*}[!hbt]
            \centering
            \includegraphics[width=\textwidth]{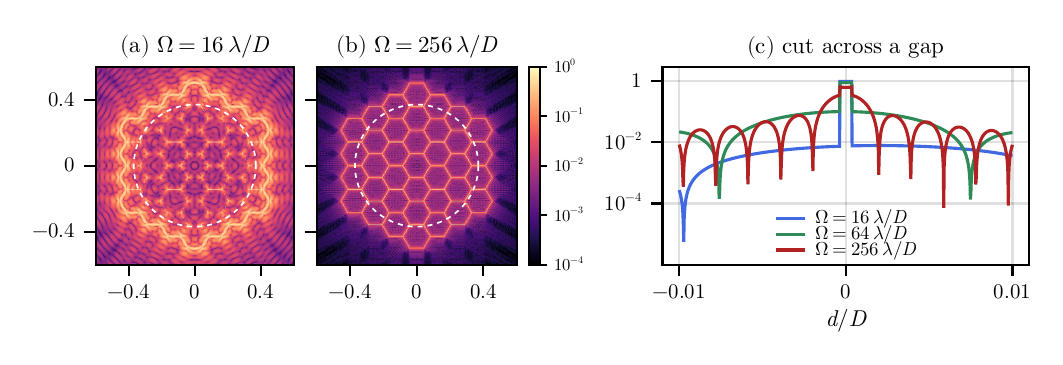}
            \caption{Error made by modelling a vortex phase mask of finite radius $\Omega$, surrounded by an opaque field stop ($\Tau = 0$), by an ideal vortex: modulus of the difference $E^\Omega_{2n} - E^\infty_{2n}$ in the Lyot plane, for pupil H and a charge-6 vortex. (a) $\Omega = 16\,\lambda/D$. (b) $\Omega = 256\,\lambda/D$. Lengths are in units of $D$; dashed: the Lyot stop. (c) As a function of the distance $d$ across the gap between the central segment and its neighbour, for $\Omega = 16$, $64$ and $256\,\lambda/D$; the gap is $7 \times 10^{-4}\,D$ wide.}
            \label{fig:extension}
        \end{figure*}

\subsection{The finiteness of the extension of the focal-plane vortex phase mask}
    \subsubsection{The field generated by a vortex phase mask of finite extension}
        Real vortex phase masks also have a finite extension. Let us model it by a vortex phase mask of radius $\Omega$ in the focal plane.
        Outside of the mask, the light goes through with a transmittance $\Tau$ that has no vortex phase: $\Tau = 0$ for an opaque field stop, and $|\Tau| = 1$ for a bare substrate. The focal-plane mask is then
        \begin{align}
            \mathcal{M}(\rho,\theta) &= \e{-\im 2n\theta} \, \mathbf{1}_{\rho < \Omega} + \Tau \, \mathbf{1}_{\rho \geq \Omega}
        \end{align}
        and, exactly as for the central imperfection,
        \begin{align}
        \label{eq:masque_fini}
            E(z)= E_{2n}^{\infty}(z) + \Tau \bigl[ E_0^{\infty}(z) - E_0^{\Omega}(z) \bigr] - \bigl[ E_{2n}^{\infty}(z) - E_{2n}^{\Omega}(z) \bigr] ,
        \end{align}
        where $E_0^{\infty}(z) = P(-z)$. The last two terms are due to the finite extension of the mask.

        As for the central imperfection, $E_{2n}^{\Omega}$ is given by equation~\ref{eq:convolution}, with the kernel $K_{2n}^{\Omega}$.

    \subsubsection{From the kernel of \citet{carlotti2014apodized} to a boundary integral}
        Appendix~\ref{ann:extension_finie} shows that, with $w = |w| \, \e{\im \varphi}$,
        \begin{equation}
        \label{eq:noyau_fini}
            K_{2n}^{\Omega}(w) = \frac{(-1)^n \, \e{-\im 2n\varphi}}{2\pi |w|^2} \int_0^{2\pi\Omega |w|} x \, J_{2n}(x) \dd x ,
        \end{equation}
        where $J_k$ is the Bessel function of the first kind of order $k$. This is the Fourier transform of the vortex phase mask of finite extension computed in equations 8 to 12 of \citet{carlotti2014apodized}, with the opposite sign convention for the charge.\footnote{If you want to compare, mind that the computation in equations 8 and 9 is up to a factor $\im^l = (-1)^{l/2}$ that comes from the integration over $\theta$, which is reintegrated in equations 10 to 12.} Its Taylor expansion is the hypergeometric series of their equation 9 and, integrated against $P$, gives back equation~\ref{eq:occultation}. For instance, in charge $2$,
        \begin{equation}
            K_2^{\Omega}(w) = \frac{\e{-\im 2\varphi}}{\pi |w|^2} \Bigl[ -1 + J_0\bigl( 2\pi\Omega|w| \bigr) + \pi\Omega|w| \, J_1\bigl( 2\pi\Omega|w| \bigr) \Bigr] .
        \end{equation}
        For $n \geq 1$, equation~\ref{eq:noyau_fini} reads
        \begin{equation}
            K_{2n}^{\Omega}(w) = K_{2n}^{\infty}(w) \, R_n\bigl( 2\pi\Omega |w| \bigr) , \qquad R_n(X) = \frac{1}{2n} \int_0^X x \, J_{2n}(x) \dd x .
        \end{equation}
        The finite extension of the mask thus only multiplies the kernel of the ideal vortex by a radial factor $R_n$, and leaves untouched its angular part $\e{-\im 2n\varphi}$, that is to say the vortex itself. The constant terms of the kernels of \cite{carlotti2014apodized} ($-1$, $2$ and $-3$ in charges $2$, $4$ and $6$ respectively) are this kernel $K_{2n}^{\infty}$ of the ideal vortex.

        Near the centre, since $J_{2n}(x) = (x/2)^{2n}/(2n)! + O(x^{2n+2})$,
        \begin{equation}
            R_n(X) = \frac{X^{2n+2}}{2^{2n+1} \, n \, (2n)! \, (2n+2)} + O\bigl( X^{2n+4} \bigr) ,
        \end{equation}
        so that $K_{2n}^{\Omega}(w) = O\bigl( |w|^{2n} \bigr)$: the finite mask removes the singularity of the kernel of the ideal vortex at $w = 0$.

        Far from the centre, since $J_{2n}(x) = \sqrt{2/(\pi x)} \cos(x - n\pi - \pi/4) + O(x^{-3/2})$, and since $\int_0^{+\infty} x \, J_{2n}(x) \dd x = 2n$ in the sense of Abel, that is to say as the limit of $\int_0^{+\infty} \e{-\varepsilon x} x \, J_{2n}(x) \dd x$ when $\varepsilon \to 0$,
        \begin{equation}
            R_n\bigl( 2\pi\Omega |w| \bigr) = 1 + \frac{\sqrt{\Omega |w|}}{n} \sin\Bigl( 2\pi\Omega |w| - n\pi - \frac{\pi}{4} \Bigr) + O\Bigl( \frac{1}{\sqrt{\Omega |w|}} \Bigr) .
        \end{equation}
        At a given $w$, $R_n$ thus does not tend to $1$ when $\Omega \to +\infty$: it oscillates around $1$ with an amplitude $\sqrt{\Omega |w|}/n$ which grows indefinitely. But the period of these oscillations in $|w|$ is $1/\Omega$, so that, integrated against any smooth function $f$, they only contribute $O\bigl( \sqrt{\Omega}/\Omega \bigr) = O\bigl( \Omega^{-1/2} \bigr)$, and
        \begin{equation}
            \iint K_{2n}^{\Omega}(w) \, f(w) \dda w \xrightarrow[\Omega \to +\infty]{} \pviint K_{2n}^{\infty}(w) \, f(w) \dda w .
        \end{equation}
        $K_{2n}^{\Omega}$ thus only tends to $K_{2n}^{\infty}$ in the sense of distributions, which is why the principal value of equation~\ref{eq:forme_generale} is needed.

        On the contrary, for an unaberrated pupil, possibly with a piston on each segment, appendix~\ref{ann:extension_finie} shows that, for $n \geq 0$,
        \begin{align}
        \label{eq:masque_fini_bord}
            & E_{2n}^{\Omega}(z) = \frac{(-1)^n}{2\im\pi} \oint_{\partial \mathbb{P}} P(z_1) \, \frac{\bigl[ (z_1 + z)^* \bigr]^n}{(z_1 + z)^{n+1}} \nonumber\\
                &\quad \times \biggl[ 1 - J_0\bigl( 2\pi\Omega |z_1 + z| \bigr) - 2 \sum_{k=1}^{n} J_{2k}\bigl( 2\pi\Omega |z_1 + z| \bigr) \biggr] \dd z_1 .
        \end{align}
        The radial factor has become the bracket, which tends to $1$ at every point when $\Omega \to +\infty$: we recover equation~\ref{eq:formule_frontiere} for $P$ constant on each segment.

        As for the Lyot coronagraph~\citep{sivaramakrishnan2001ground, sivaramakrishnan2005lyot}, the finite extension of the mask creates fringes along the edges of the pupil, and it does not act on the light of gaps narrower than $1/\Omega$, which is not masked by the Lyot stop. For such gaps, one needs to use $E_{2n}^{\Omega}$ given by equation~\ref{eq:masque_fini_bord}, and not $E_{2n}^{\infty}$.
        Figure~\ref{fig:extension} shows the dependence on $\Omega$ of the difference $E_{2n}^{\Omega} - E_{2n}^{\infty}$.

\section{Comparison with a Fourier-based code}
\label{sec:classique}
    \begin{figure*}[!hbt]
        \centering
        \includegraphics[width=\textwidth]{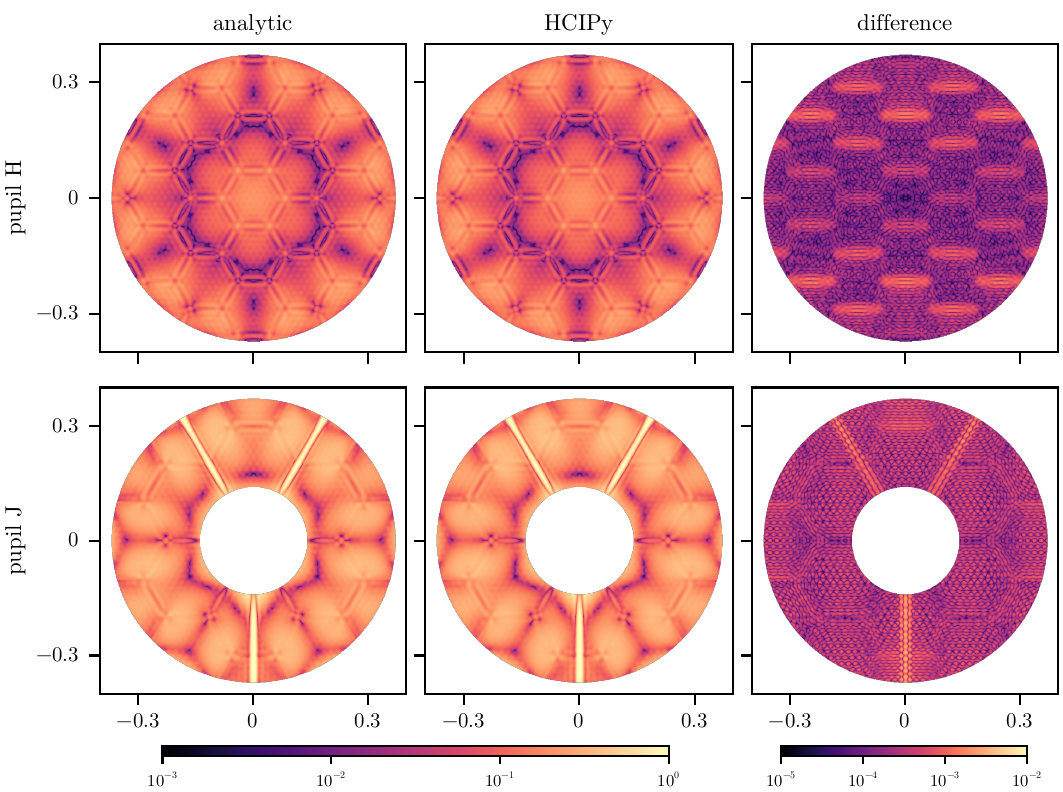}
\caption{$|E|$ inside the Lyot stop for pupils H (top) and J (bottom).  $E = E^\Omega_{2n} - E^\omega_{2n}$ (left), field computed by HCIPy with $N = 1024$ pixels across $D$ (centre), and absolute value of the difference (right). Charge-6 vortex phase mask, radius $\Omega = 64 \lambda/D$, an opaque field stop ($\Tau = 0$), opaque central disc of radius $\omega = 0.5\lambda/D$ ($\tau = 0$); lengths in units of $D$.}        
        \label{fig:classique}
    \end{figure*}
    In this section, I compare the analytic expressions for $E$ with the result of a simulation by HCIPy~\citep{por2018high}.\footnote{The calculation of the analytic formula is a simple Julia code~\citep{bezanson2017julia}. If you want the code, just send me an e-mail, and I will gladly share it.} This is just a first check, and by no means an extensive comparison of focal-plane versus pupil-plane methods.
    The goal is to try a first evaluation of if and where the analytic expressions can serve as reference for the simulation of vortex coronagraphs, in the spirit of the subtraction of a reference field with the perfect\_coro keyword in Asterix~\citep{mazoyer2026asterix}. 
    
    My reference cases are pupils H and J, a charge-6 vortex phase mask of radius $\Omega = 64\,\lambda/D$ surrounded by an opaque field stop, with an opaque central disc of radius $\omega = 0.5\,\lambda/D$. I did my best as a non-power user of HCIPy to use it in reasonably favourable conditions. Namely, I used grey pupils and grey focal-plane mask edge, windows four times larger than the default setting for the multi-scale fractal-like levels of computation, with a dedicated matrix Fourier transform for the central disc, and up to $N = 2048$ pixels across $D$.\footnote{My laptop crashed twice when I tried $N=4096$, even though it seems to have enough RAM that it should be able to handle it, so I gave up at 2048.}

    As you can see on left and centre columns of figure~\ref{fig:classique}, the two methods are mostly in agreement. 
    Let us now dive into the differences between them, the right column of the figure and table~\ref{tab:classique}.
    
        \begin{table}[!h]
        \centering
        \setlength{\tabcolsep}{4.5pt}
        \begin{tabular}{lcccc}
            $N$ & 256 & 512 & 1024 & 2048  \\
            \hline
            \multicolumn{5}{l}{Lyot plane, mask of figure~\ref{fig:classique}} \\
            H & $4.2\,10^{-3}$ & $1.5\,10^{-3}$ & $3.4\,10^{-4}$ & $1.7\,10^{-4}$ \\
            J & $5.4\,10^{-3}$ & $1.7\,10^{-3}$ & $4.7\,10^{-4}$ & $3.6\,10^{-4}$  \\
            \multicolumn{5}{l}{Lyot plane, ideal vortex} \\
            H & $9.1\,10^{-2}$ & $8.2\,10^{-2}$ & $5.5\,10^{-2}$ & $3.6\,10^{-2}$ \\
            J & $8.5\,10^{-2}$ & $6.7\,10^{-2}$ & $4.1\,10^{-2}$ & $2.9\,10^{-2}$ \\
            \multicolumn{5}{l}{Detector plane, mask of figure~\ref{fig:classique}} \\
            H & $1.1\,10^{-9}$ & $1.5\,10^{-10}$ & $5.3\,10^{-12}$ & $5.4\,10^{-13}$ \\
            J & $2.8\,10^{-9}$ & $2.4\,10^{-10}$ & $8.9\,10^{-12}$ & $8.5\,10^{-13}$ 
        \end{tabular}
		\caption{Difference between HCIPy and the analytic model as a function of the number $N$ of pixels across $D$ for a vortex of charge $2n = 6$. 
		Lyot plane: $\bigl\langle |E- E_{\mathrm{HCIPy}}|^2 \bigr\rangle^{1/2}$, where $\langle \cdot \rangle$ is the mean over the Lyot stop, with $E = E^\Omega_{2n} - E^\omega_{2n}$ for the mask of figure~\ref{fig:classique}, and $E = E^\infty_{2n}$ for an ideal vortex (HCIPy in its default settings). 
		Detector plane: $\bigl\langle |\TF{L E} - \TF{L E_{\mathrm{HCIPy}}}|^2 \bigr\rangle / I_0$, where $\langle \cdot \rangle$ is the mean over the angular separations between $2$ and $30 \lambda/D$, for the mask of figure~\ref{fig:classique}, and $I_0 = \bigl| \iint L P \dda z \bigr|^2$ is the on-axis intensity without coronagraph. For comparison, $\bigl\langle |\TF{L E}|^2 \bigr\rangle / I_0 = 4.5 \times 10^{-5}$ for H and $2.0 \times 10^{-4}$ for J.}
		\label{tab:classique}

    \end{table}        
    
    In the Lyot plane, the difference is concentrated along the edges of the segments and along the spiders. I attribute it to the fact that the pixel grid cannot represent the edges of the segments and the spiders exactly without unreasonable oversampling levels. 
    In the case of a vortex of finite extension, the root mean square of the difference scales roughly in $N^{-2}$ and reaches a floor around $10^{-4}$ set by the sampling of the focal plane. 
    In the case of an ideal vortex, the grid truncates the focal plane, which creates the fringes observed in section~\ref{sec:taille_finie}. In that case the root mean square of the difference  decreases only as $N^{-1/2}$. 
    In the plane of the detector, for both pupils, one has to take $N \geq 1024$ to have a numerical error below $10^{-10}$, which has already been noticed on the case of a circular pupil (see e.g. the commentaries in~\cite{mazoyer2026asterix}).
	Finally, for pupil H, which has order-6 symmetry, for the charge-4 vortex and the charge-8 vortex, the on-axis leakage should be exactly zero (section~\ref{sec:symetrie}), even with the circular mask and central disc. However, since the square grid breaks the order of the symmetry of the pupil and introduces an artefactual order-2 symmetry (common divider of 4 and 6), HCIPy gives an on-axis leakage between $10^{-12}$ and $10^{-6}$, depending on the charge and on how the central disc is implemented.

    These differences suggest that the analytic model might be useful to calibrate the settings of Fourier propagation routines, especially for quantities that are small or that vanish exactly.

\section{Conclusion and perspectives}
\label{sec:conclusion}
I have established an analytic expression of the electric field in the Lyot plane of a vortex coronagraph as a boundary integral in the pupil plane in the case of monochromatic light at the design wavelength of the mask. It has a closed form for pupils whose edges are line segments and circular arcs, which allows discretisation-free calculations that stay exact whatever the symmetry of the pupil. The expressions are fully analytic for pistons at any amplitude, and for small aberrations that are polynomial on each segment, such as Zernike polynomials. For other aberrations, one can use a quadrature of the surface integral. These expressions give the sensitivity of the field to the pistons and tip-tilts of the segments, which tolerancing studies currently obtain from end-to-end simulations~\citep{ruane2017performance, leboulleux2026tradeoff}, and the fields of the segments from which the matrix of PASTIS is built~\citep{leboulleux2018pair}. They also have simple analytic derivatives with respect to the geometry of the pupil that can be used for shape optimisation.

In future work, I would like to include these expressions in propagation codes after a careful study of where they might be helpful.

Since I believe the ideas developed in this article can be applied to other focal-plane phase mask coronagraphs (after all, the origin of this article is some questions I had on the four-quadrant phase mask coronagraph), I would also like to obtain a general family of models for all the azimuthal phase mask coronagraphs, which would encompass the vortex, the four-quadrant phase mask coronagraph, the eight-octant phase mask coronagraph~\citep{murakami2008eight}, and maybe others in the same framework, as boundary integrals for a singular pupil-plane operator. 

\begin{acknowledgements}
	The work that led to this article has been funded by the direction scientifique générale de l’ONERA, notably in the framework of the projet Alioth and the PR EXO-SAT.
	It was also funded by the département traitement de l’information et systèmes de l’ONERA.
	This project has received funding from the European Research Council (ERC) under the European Union’s Horizon Europe research and innovation programme under the grant agreement \#101230218.
	I thank Jean-Michel Le Duigou, from CNES, for his constant support of the high-contrast imaging community in France.
	I thank Pierre Baudoz, Élise Colin, Johan Mazoyer, and Laurent Mugnier for fruitful discussions while preparing this article. Pierre, in particular, after first hearing the idea of the pupil-to-pupil propagator for the 4QPM, incited me to study the vortex. 
	I thank  Iva Laginja for hearing out my rambling and for asking if it could be applied to the vortex, Lucie Leboulleux for our discussions on the coronagraph as an operator over the years, and Florent Dupont for the discussions on his ideas to use analytic techniques, including complex-analytic ones, during our musing on kernels of said operators. I thank Hanae Labriji for our discussions on analytic representations of light propagation.
	I thank the Göttingen Digitisation Centre, which made my bibliography much easier.
	This work benefited from free access to Claude Opus through a Claude team plan for scientists, for which I thank Anthropic. Please see appendix~\ref{ann:usage_IA} for a full account of the use of generative artificial intelligence in the making of this paper.
	I thank Xavier Claeys, who was the first person to put a book by Rudin in my hands, and who taught me about boundary integral techniques. It were those ideas he planted through his teaching that ultimately led to this article. 

	Finally, I thank very much Élisabeth, Samuel and Alexandra for their patience during the last few weeks before the submission of this article.	
\end{acknowledgements}

%\todo{Rapporteurs pertinents : Alexis, Kevin Fogarty ou Garreth Ruane + André Ferrari pour la partie maths}

    \bibliographystyle{aa_lien} % style aa.bst
    \bibliography{biblio} % your references Yourfile.bib

%%%%%%%%%%%%%%%%%%%%%%%%%%%%%%%%%%%%%%%%%%%%%%%%%%%%%%%%%%%%%%
% WARNING
% Please note that we have included the references below in
% order to compile the document, but we ask you to:
%
% - use BibTeX with the regular commands:

% - join the .bib files when you upload your source files
%%%%%%%%%%%%%%%%%%%%%%%%%%%%%%%%%%%%%%%%%%%%%%%%%%%%%%%%%%%%%%

%%%%%%%%%%%%%%%%%%%%%%%%%%%%%%%%%%%%%%%%%%%%%%%%%%%%%%%%%%%%%%%
% Appendices must be placed after   \end{thebibliography}
% They will be placed automatically on a new page.
%%%%%%%%%%%%%%%%%%%%%%%%%%%%%%%%%%%%%%%%%%%%%%%%%%%%%%%%%%%%%%%

\begin{appendix}
\nolinenumbers
\section{Derivation of the field in the Lyot plane as an integral on the edge of the pupil for a polyanalytic field in the entrance pupil} 
\label{app:integrale_de_bord}
    \subsection{The motive: make the calculation tractable by moving from a surface integral to a boundary integral}
        In the case of an unaberrated pupil, especially for an elementary shape like a disc, or a square, or a collection of hexagons, it is tempting to try to write the integral over the surface of the pupil in equation~\ref{eq:forme_generale} as an integral on the edge of the pupil, in order to lighten the computational cost and maybe gain theoretical insights for some special pupil shapes.

    \subsection{The means: Green’s theorem}
        The natural way to do just that is to use Green’s theorem.\footnote{Green’s theorem, also called Ostrogradski’s theorem, or Stokes’ theorem, is simply a generalisation to the dimension two of Newton’s and Leibniz’s theorem which states that $\int_a^b \dd f / \dd x = f(b)-f(a)$. } In the context of complex analysis, the statement of Green’s theorem is the following.

        Let $D$ be a reasonable part of $\mathbb{C}$ with boundary $\partial D$.\footnote{For example, if $D$ is the disc of radius $R$, $\partial D$ is the circle of radius $R$. The sense of propagation on $\partial D$ is so that the inner part is on the left, so that it is anti-clockwise if $\partial D$ is a full circle, as is usual in mathematics. The symbol $\oint$ means that the integral is taken over a closed boundary (typically, a whole circle but not a line segment). Here $D$ is regarded as reasonable if it is an open bounded subset of $\mathbb{C}$ and $\partial D$ is a finite union of piecewise continuously differentiable, non-intersecting closed curves. Typically, a hexagon with an annulus-shaped or circle-shaped hole is reasonable. }
        Let $G$ be a reasonably well-behaved function on $D$.\footnote{We will regard $G$ as reasonably well-behaved if it is continuously differentiable on an open set containing all of $D$ and $\partial D$.}

        \begin{equation}
            \iint_D \frac{\partial G}{\partial z_1^*}(z_1,z_1^*) \dda z_1 = \frac{1}{2\im } \oint_{\partial D} G (z_1,z_1^*) \dd z_1 .
        \end{equation}

        In our case, by comparison with equation~\ref{eq:forme_generale}, we are looking to find some function $G$ on some set $D$ such that
        \begin{align}
            \iint_D \frac{\partial G}{\partial z_1^*}(z_1,z_1^*) \dda z_1 = \dfrac{(-1)^n |n|}{\pi} \pviint_\mathbb{C} P(z_1) \dfrac{\left[(z_1 - z)^*\right] ^{n-1}}{(z_1-z)^{n+1}} \dda z_1 .
        \end{align}

    \subsection{The weapon: carving out the singularity}
        It is time to make explicit the integration domain $D$ to ensure that it is reasonable and that our function $G$ be reasonably well-behaved. To do so, we will have to keep away from the singularity in $z$ of 
        \begin{equation}
            P(z_1) \dfrac{\left[(z_1 - z)^*\right] ^{n-1}}{(z_1-z)^{n+1}} .
        \end{equation}
        
        Since $P(z_1) = 0$ for any $z_1$ out of the pupil,
        \begin{align}
            \dfrac{(-1)^n |n|}{\pi} & \pviint_\mathbb{C} P(z_1) \dfrac{\left[(z_1 - z)^*\right] ^{n-1}}{(z_1-z)^{n+1}} \dda z_1 \nonumber \\
            & = \lim_{\varepsilon \to 0} \dfrac{(-1)^n |n|}{\pi} \iint_{\mathbb{P}\setminus \mathbb{D}_{\varepsilon}}  P(z_1) \dfrac{\left[(z_1 - z)^*\right] ^{n-1}}{(z_1-z)^{n+1}} \dda z_1,            \end{align}
        where $\mathbb{P}\setminus \mathbb{D}_{\varepsilon}$ is the support of the pupil from which is excluded $\mathbb{D}_{\varepsilon}$, the small disc of radius $\varepsilon$ centred at $z$ (so that we are able to cover the case where $z$ is inside the pupil). Then we have a reasonable domain $D$ whose boundary $\partial D$ is the union of $\partial \mathbb{P}$, the boundary of the pupil, with $C_\varepsilon$, the small circle of radius $\varepsilon$ centred at $z$. 

    \subsection{The opportunity: limiting the calculation to a certain class of pupil functions}
        Now, let us suppose that, where it is non-zero, $P$ is such that
        \begin{equation}
            \dfrac{\partial^{m+1} P}{\partial z_1^{*\,m+1}} = 0
        \end{equation}
        for some natural integer $m$.
        This is a very strong hypothesis. It is true with $m = 0$ if we are looking at an unaberrated, unapodised pupil, since in that case $P$ is constant where it is non-zero, and it is true for any polynomial in $x$ and $y$, but it is an assumption that will not be true in general. 
        
        Under this assumption, we simply want a function $G$ such that
        \begin{equation}
            \frac{\partial G}{\partial z_1^*} = \dfrac{(-1)^n |n|}{\pi} P(z_1) \dfrac{\left(z_1^* - z^*\right)^{n-1}}{(z_1-z)^{n+1}} .
        \end{equation}
        Let us write $P$ as a function of $z_1$ and $z_1^*$. We can look at it for a moment as just a function of $z_1^*$ and take its Taylor series (which is finite since we chose precisely $\partial^{m+1} P / \partial z_1^{*\,m+1} = 0$ so that it is finite). That way we will make terms in $\left(z_1^* - z^*\right)^k$ appear and we will be able to integrate them.
        \begin{equation}
            P(z_1, z_1^*) = \sum_{k=0}^{m} \frac{\left(z_1^* - z^*\right)^k}{k!} \frac{\partial^k P}{\partial z_1^{*\,k}}(z_1, z^*) ,
        \end{equation}
        \begin{align}
            \frac{\partial G}{\partial z_1^*} &= \dfrac{(-1)^n |n|}{\pi} \sum_{k=0}^{m} \frac{1}{k!} \frac{\partial^k P}{\partial z_1^{*\,k}}(z_1, z^*) \times \dfrac{\left(z_1^* - z^*\right)^{n+k-1}}{(z_1-z)^{n+1}} ,
        \end{align}
        so we have
        \begin{align}
            G &= \dfrac{(-1)^n |n|}{\pi} \sum_{k=0}^{m} \frac{1}{k!} \frac{\partial^k P}{\partial z_1^{*\,k}}(z_1, z^*) \frac{1}{(z_1-z)^{n+1}} \nonumber\\
              &\qquad \times \int \left(z_1^* - z^*\right)^{n+k-1} \dd z_1^* .
        \end{align}
        The integral is now easy to calculate. In the general case,
        \begin{equation}
            \int \left(z_1^* - z^*\right)^{n+k-1} \dd z_1^* = \frac{1}{n+k} \left(z_1^* - z^*\right)^{n+k} ,
        \end{equation}
        with an exception if $k=-n$, in which case\footnote{I use the trick to use $\partial \log|z|^2/\partial z^* = \partial \log (zz^*)/\partial z^* = z/zz^* = 1/z^*$ as the primitive in order to avoid the problem of multivaluation of the logarithm, which would make Green’s theorem much trickier to apply.}
        \begin{equation}
            \int \left(z_1^* - z^*\right)^{-1} \dd z_1^* = \log |z_1 - z|^2 .
        \end{equation}

        Consequently, we have found our function $G$, namely it is
        \begin{align}
        \label{eq:G_polyanalytique}
            G = \dfrac{(-1)^n |n|}{\pi} \Biggl[ & \sum_{\substack{k=0 \\ k \neq -n}}^{m} \frac{1}{k!\,(n+k)} \frac{\partial^k P}{\partial z_1^{*\,k}}(z_1, z^*)  \times \dfrac{\left(z_1^* - z^*\right)^{n+k}}{(z_1-z)^{n+1}} \nonumber\\
               &\quad + \frac{1}{(-n)!} \frac{\partial^{-n} P}{\partial z_1^{*\,-n}}(z_1, z^*) \dfrac{\log |z_1 - z|^2}{(z_1-z)^{n+1}} \Biggr] .
        \end{align}
        The term in logarithm is included only if $m \geq -n$. 

    \subsection{Piecing the puzzle together}
        Let us apply Green’s theorem with all the pieces that we carefully crafted. We get\footnote{The integration variable $z_1$ has to travel clockwise on $C_\varepsilon$ to make the inner part of $D$ stay on its left, so we put a minus sign in front of the integral in $C_\varepsilon$ and travel anti-clockwise, as is customary in analysis. }
        \begin{align}
            \dfrac{(-1)^n |n|}{\pi} &\pviint_\mathbb{C} P(z_1) \dfrac{\left[(z_1 - z)^*\right] ^{n-1}}{(z_1-z)^{n+1}} \dda z_1 \nonumber \\
                  & = \frac{1}{2\im} \oint _{\partial \mathbb{P}} G \dd z_1 - \lim_{\varepsilon\to 0} \frac{1}{2\im} \oint _{C_\varepsilon} G \dd z_1 .
        \end{align}

    \subsection{Making a cumbersome witness disappear}
        Let us now take care of the integral on the small circle $C_\varepsilon$, whose centre is $z$ and radius $\varepsilon$. 
        We are looking to calculate, for each $k \neq -n$,
        \begin{equation}
            I = \lim_{\varepsilon \to 0} \oint_{C_\varepsilon} \frac{\partial^k P}{\partial z_1^{*\,k}}(z_1, z^*) \, \frac{\left(z_1^* - z^*\right)^{n+k}}{(z_1-z)^{n+1}} \dd z_1 ,
        \end{equation}
        and, if $m \geq -n$, the same integral with $\log |z_1 - z|^2$ in place of $\left(z_1^* - z^*\right)^{n+k}$ for $k = -n$.
        On the small circle, any $z_1 \in C_\varepsilon$ can be parametrised as 
        \begin{equation}
            z_1 = z+ \varepsilon\e{\im t_2},
        \end{equation}
        with $t_2 \in [0,2\pi[$.

        With this parametrisation,
        \begin{equation}
            \dd z_1 = \varepsilon \im \e{\im t_2} \dd t_2,     
        \end{equation}
        \begin{align}
            I &= \lim_{\varepsilon \to 0} \int_{t_2 = 0}^{2\pi} \frac{\partial^k P}{\partial z_1^{*\,k}}\left(z + \varepsilon \e{\im t_2}, z^*\right)  \times \frac{\varepsilon^{n+k} \e{-\im t_2 (n+k)}}{\varepsilon^{n+1} \e{\im t_2 (n+1)}} \, \im \varepsilon \e{\im t_2} \dd t_2 \\
              &= \lim_{\varepsilon \to 0} \im \int_{t_2 = 0}^{2\pi} \frac{\partial^k P}{\partial z_1^{*\,k}}\left(z + \varepsilon \e{\im t_2}, z^*\right) \times \varepsilon^{k} \e{-\im (2n+k) t_2} \dd t_2 .
        \end{align}
        In the case where $k = -n$,
        \begin{align}
            I &= \lim_{\varepsilon \to 0} \im \int_{t_2 = 0}^{2\pi} \frac{\partial^{-n} P}{\partial z_1^{*\,-n}}\left(z + \varepsilon \e{\im t_2}, z^*\right)  \times 2 \varepsilon^{-n} \log \varepsilon \, \e{-\im n t_2} \dd t_2 .
        \end{align}

        In the generic case, $k > 0$ and $k \neq -n$, $I = 0$ as the product of a term which tends towards $0$, $\varepsilon^k$, by an integral of bounded modulus, since $\partial^k P / \partial z_1^{*\,k}(\cdot\,, z^*)$ is continuous in $z$.

        In the case $k = 0$,
        \begin{align}
            I &= \lim_{\varepsilon \to 0} \im \int_{t_2 = 0}^{2\pi} P\left(z + \varepsilon \e{\im t_2}, z^*\right) \e{-\im 2n t_2} \dd t_2 \\
              &= \im \int_{t_2 = 0}^{2\pi} P(z, z^*) \e{-\im 2n t_2} \dd t_2
        \end{align}
        because $P$ is continuous in $z$. Then $P(z, z^*)$ is constant with respect to $t_2$, and since 
        \begin{align}
            \int_{t_2 = 0} ^{2\pi}  \e{-\im2n t_2} \dd t_2 = \dfrac{\im}{2n} \times [1-1] = 0,
        \end{align}
        we have $I = 0$.

        In the case $k = -n$,  $2 \varepsilon^{-n} \log \varepsilon \xrightarrow[\varepsilon \to 0]{} 0$, (remember $-n = k > 0$), so  $I = 0$ too.

        We have shown that the integral over $C_\varepsilon$ vanishes, and so we are left with an expression of the electric field which contains only boundary integrals.

    \subsection{The verdict: the field in the Lyot plane as a boundary integral.}
        Finally, in the case where $\partial^{m+1} P / \partial z_1^{*\,m+1} = 0$ where $P$ is non-zero, we have the following equation for the electric field:
        \begin{align}
            E(-z) &= \frac{(-1)^n |n|}{2\im \pi} \nonumber\\ 
            &\times \Biggl[ \sum_{\substack{k=0 \\ k \neq -n}}^{m} \frac{1}{k!\,(n+k)} 
                  \times \oint_{\partial \mathbb{P}} \frac{\partial^k P}{\partial z_1^{*\,k}}(z_1, z^*) \, \frac{\left(z_1^* - z^*\right)^{n+k}}{(z_1-z)^{n+1}} \dd z_1 \nonumber\\
                  &\quad + \frac{1}{(-n)!} \oint_{\partial \mathbb{P}} \frac{\partial^{-n} P}{\partial z_1^{*\,-n}}(z_1, z^*)  \times \frac{\log |z_1 - z|^2}{(z_1-z)^{n+1}} \dd z_1 \Biggr] ,
        \end{align}
        where the second term is present only if $m \geq -n$.

\section{Derivation of the field in the Lyot plane generated by a pupil whose edge is a line segment}
\label{ann:segment}
    Let us use equation~\ref{eq:formule_frontiere} to calculate the field in the Lyot plane generated by a line segment $[AB]$.
    
    In order to do that, we need to calculate the integrals
    \begin{equation}
        \int_{z_1 \in [AB]} \frac{\partial^k P}{\partial z_1^{*\,k}}(z_1, z^*) \,
              \frac{\left(z_1^* - z^*\right)^{n+k}}{\left(z_1 - z\right)^{n+1}} \dd z_1,
    \end{equation}
    where the line segment $[AB]$ is parametrised as
    \begin{equation}
        z_1(\mu) = z_B\,\mu + z_A\,(1-\mu) \ ; \qquad \mu \in [0;1],
    \end{equation}
    so
    \begin{equation}
        \mathrm{d}z_1^* = \frac{z_B^* - z_A^*}{z_B - z_A} \dd z_1 .
    \end{equation}

    From now on in this section, I take $P$ polynomial in $z_1$ and $z_1^*$, and $n > 0$, in order to be able to calculate the integral. For $n < 0$, we use the symmetry $\left( \mathcal{R}^{-2n}\{P\} \right)^* = \mathcal{R}^{2n}\{P^*\}$, since $P^*$ is also a polynomial in $z_1$ and $z_1^*$.
    
    $\partial^k P / \partial z_1^{*\,k}(z_1, z^*)$ is polynomial in $z_1$. Let us write its series around $z$, with $a$ running from $0$ to the degree of $P$ in $z_1$:
    \begin{equation}
        \frac{\partial^k P}{\partial z_1^{*\,k}}(z_1, z^*) = \sum_{a} \frac{1}{a!} \frac{\partial^{a+k} P}{\partial z_1^{a} \, \partial z_1^{*\,k}}(z, z^*) \, (z_1 - z)^a .
    \end{equation}
    I change variable to get $z_2 = z_1 - z$, so that we only need to calculate the integrals
    \begin{equation}
        I_{a,k} = \int_{z_1 \in [AB]} \frac{z_2^{*\,(n+k)}}{z_2^{\,n+1-a}} \dd z_2 .
    \end{equation}

    Now let’s integrate by parts in order to lower the power of $z_2^*$.\footnote{It seems a bit dropped from the sky expressed like that, but it’s a natural move if you try to make the calculation for a charge-two vortex and no aberration, i.e.\ with $n=1$ and $k=0$ (so $a=0$).}
    \begin{equation}
        \mathrm{d}(uv) = u \dd v + v \dd u
    \end{equation}
    For $a \neq n$,
    \begin{align}
        u &= z_2^{*\,(n+k)} , & \mathrm{d}u &= (n+k)\, z_2^{*\,(n+k-1)} \dd z_2^* \\
        \mathrm{d}v &= z_2^{-(n+1-a)} \dd z_2 , & v &= -\frac{1}{n-a}\, z_2^{-(n-a)}
    \end{align}
    \begin{align}
        I_{a,k} &= -\frac{1}{n-a} \left[ \frac{z_2^{*\,(n+k)}}{z_2^{\,n-a}} \right]_A^B + \frac{n+k}{n-a} \int_{z_1 \in [AB]} \frac{z_2^{*\,(n+k-1)}}{z_2^{\,n-a}} \, \frac{z_B^* - z_A^*}{z_B - z_A} \dd z_2 .
        \end{align}
    Let’s write $z_B - z_A = r_{AB}\, \e{\im t_{AB}}$
    \begin{equation}
        I_{a,k} = -\frac{1}{n-a} \left[ \frac{z_2^{*\,(n+k)}}{z_2^{\,n-a}} \right]_A^B
              + \frac{n+k}{n-a} \, \e{-2\im t_{AB}} \, I_{a+1,\,k-1} .
    \end{equation}

    We have found a recurrence relation, along which $a + k$ stays constant. Let us write $b = \e{-2\im t_{AB}}$. By unrolling the recurrence $L$ times,
    \begin{align}
        I_{a,k} &= - \sum_{p=0}^{L-1} b^p \frac{(n+k)!}{(n+k-p)!} \, \frac{1}{\prod_{l=0}^{p} (n-a-l)} \left[ \frac{z_2^{*\,(n+k-p)}}{z_2^{\,n-a-p}} \right]_A^B \nonumber\\
                &\quad + b^L \frac{(n+k)!}{(n+k-L)!} \, \frac{1}{\prod_{l=0}^{L-1} (n-a-l)} \, I_{a+L,\, k-L} .
    \end{align}
    We can unroll the recurrence as long as the power of $z_2^*$ is positive and the power of $z_2$ at the denominator is not $1$. There are three cases.

    First case: if $a = k = 0$, we stop at $L = n$, and we need $I_{n,-n}$.
    
    Second case: $a > n$, the power of $z_2$ at the denominator is never $1$, we stop at $L = n + k$, and we need $I_{a+n+k,\,-n}$.
    
    Third case: the power of $z_2$ at the denominator reaches $1$ before the power of $z_2^*$ reaches $0$: we stop at $L = n - a$, and we need $I_{n,\,a+k-n}$.

    So we actually just need to calculate $I_{a,-n}$ and $I_{n,k}$.
    For $a \neq n$,
    \begin{equation}
        I_{a,-n} = \int_{z_1 \in [AB]} z_2^{\,a-n-1} \dd z_2
            = \frac{1}{a-n} \Bigl[ z_2^{\,a-n} \Bigr]_A^B ,
    \end{equation}
    and
    \begin{equation}
        I_{n,-n} = \int_{z_1 \in [AB]} \frac{1}{z_2} \dd z_2
            = \left[ \log z_2 \right]_{z_A - z}^{z_B - z}
            = \log \frac{z_B - z}{z_A - z} .
    \end{equation}

    For $I_{n,k}$, since $\mathrm{d}z_2^* = b \dd z_2$ along the line segment, $z_2^* - b \, z_2$ is a constant, which we write $z_{10}$:
    \begin{equation}
        z_{10} = (z_A - z)^* - b \, (z_A - z) .
    \end{equation}
    Then
    \begin{align}
        I_{n,k} &= \int_{z_1 \in [AB]} \frac{\left( b \, z_2 + z_{10} \right)^{n+k}}{z_2} \dd z_2 \nonumber\\
                &= \sum_{j=0}^{n+k} \binom{n+k}{j} b^j \, z_{10}^{\,n+k-j} \int_{z_1 \in [AB]} z_2^{\,j-1} \dd z_2 \nonumber\\
                &= z_{10}^{\,n+k} \log \frac{z_B - z}{z_A - z} + \sum_{j=1}^{n+k} \binom{n+k}{j} \frac{b^j \, z_{10}^{\,n+k-j}}{j} \Bigl[ z_2^{\,j} \Bigr]_A^B .
    \end{align}

    Plugging the integrals $I_{a,-n}$ and $I_{n,k}$ into the unrolled recurrence, we get, for $a \leq n$,
    \begin{align}
    \label{eq:segment_Iak}
        I_{a,k} &= \binom{n+k}{n-a} b^{n-a} \Biggl\{ z_{10}^{\,a+k} \log \frac{z_B - z}{z_A - z} \nonumber\\
                &\qquad + \sum_{j=1}^{a+k} \binom{a+k}{j} \frac{b^j \, z_{10}^{\,a+k-j}}{j} \Bigl[ (z_B - z)^j - (z_A - z)^j \Bigr] \Biggr\} \nonumber\\
                &\quad - \sum_{p=0}^{n-a-1} b^p \frac{(n+k)!\,(n-a-p-1)!}{(n+k-p)!\,(n-a)!} \nonumber\\
                &\qquad \times \left[ \frac{\left(z_B^* - z^*\right)^{n+k-p}}{\left(z_B - z\right)^{n-a-p}} - \frac{\left(z_A^* - z^*\right)^{n+k-p}}{\left(z_A - z\right)^{n-a-p}} \right] ,
    \end{align}
    and for $a > n$,
    \begin{align}
        I_{a,k} &= \sum_{p=0}^{n+k} (-b)^p \frac{(n+k)!\,(a-n-1)!}{(n+k-p)!\,(a-n+p)!} \nonumber\\
                &\quad \times \Bigl[ \left(z_B^* - z^*\right)^{n+k-p} (z_B - z)^{a-n+p} \nonumber\\
                &\qquad - \left(z_A^* - z^*\right)^{n+k-p} (z_A - z)^{a-n+p} \Bigr] ,
    \end{align}
        with
    \begin{equation}
        b = \frac{z_B^* - z_A^*}{z_B - z_A} \quad \text{and} \quad z_{10} = (z_A - z)^* - \frac{z_B^* - z_A^*}{z_B - z_A} \, (z_A - z) .
    \end{equation}
    Conclusion: for a line segment, with $P$ polynomial in $z_1$ and $z_1^*$,
    \begin{equation}
        E(-z) = \frac{(-1)^n |n|}{2\im \pi} \sum_{k=0}^{m} \sum_{a} \frac{1}{k!\,(n+k)\,a!} \frac{\partial^{a+k} P}{\partial z_1^{a} \, \partial z_1^{*\,k}}(z, z^*) \, I_{a,k} ,
    \end{equation}
    where $I_{a,k}$ is given by the unrolled recurrence above.

\section{Derivation of the field in the Lyot plane generated by a pupil whose edge is a circular arc}
\label{ann:arc}
    Now that we found a closed-form expression for any pupil whose edge is made of line segments, let us use equation~\ref{eq:formule_frontiere} to calculate the field in the Lyot plane generated by a circular arc $\overset{\frown}{AB}$ of centre $c$ and radius $R$. By combining it with equation~\ref{eq:segment} (the one for line segments), it will give us the field for most real-life telescope pupils.

    As in appendix~\ref{ann:segment}, I take $P$ polynomial in $z_1$ and $z_1^*$, and $n > 0$, and I write $\partial^k P / \partial z_1^{*\,k}(z_1, z^*)$ as a series around $z$. Then the field is given by equation~\ref{eq:segment}, and we need to calculate the integrals
    \begin{equation}
        I_{a,k} = \int_{z_1 \in \overset{\frown}{AB}} \frac{\left(z_1^* - z^*\right)^{n+k}}{\left(z_1 - z\right)^{n+1-a}} \dd z_1 .
    \end{equation}

    Let us centre the coordinates on $z$.
    \begin{equation}
        z_2 = z_1 - z
    \end{equation}
    \begin{equation}
        I_{a,k} = \int_{z_1 \in \overset{\frown}{AB}} \frac{z_2^{*\,(n+k)}}{z_2^{\,n+1-a}} \dd z_2
    \end{equation}

    In order to write $z_2^*$ as a function of $z_2$, we will go back to $z_1$.

    The circular arc $\overset{\frown}{AB}$ is given by $|z_1 - c| = R$.
    \begin{align}
        |z_1 - c|^2 &= R^2 \\
        (z_1 - c)(z_1 - c)^* &= R^2 \\
        (z_2 + z - c)(z_2 + z - c)^* &= R^2 \\
        z_2^* &= \frac{R^2}{z_2 + z - c} - (z - c)^*
    \end{align}
    \begin{align}
        I_{a,k} &= \int_{z_1 \in \overset{\frown}{AB}} \left[ \frac{R^2}{z_1 - c} - (z - c)^* \right]^{n+k} \times \frac{1}{\left(z_1 - z\right)^{n+1-a}} \dd z_1
        \label{eq:arc_z1}
        \end{align}

    \subsection{A general formula}
        For $a > n$, the integrand has no pole at $z_1 = z$, and equation~\ref{eq:arc_sans_pole} of the next subsection is valid for any $z$. So here, I take $a \leq n$.

        Let’s write $\zeta_3 = \dfrac{1}{z_1 - z} = \dfrac{1}{z_2}$.
        \begin{align}
            z_1 &= z + \frac{1}{\zeta_3} \\
            \mathrm{d}z_1 &= -\frac{1}{\zeta_3^2} \dd \zeta_3
        \end{align}
        \begin{align}
            I_{a,k} &= \int_{z_1 \in \overset{\frown}{AB}} \left[ \frac{R^2}{z - c + \frac{1}{\zeta_3}} - (z - c)^* \right]^{n+k} \times \zeta_3^{\,n+1-a} \times \left( \frac{-1}{\zeta_3^2} \right) \dd \zeta_3 \nonumber\\
                &= -\int_{z_1 \in \overset{\frown}{AB}} \zeta_3^{\,n-1-a} \left[ \frac{R^2 \zeta_3}{1 + (z - c) \zeta_3} - (z - c)^* \right]^{n+k} \dd \zeta_3
        \end{align}

        Now let’s write $w_4 = 1 + (z - c) \zeta_3$
        \begin{align}
            w_4 &= 1 + \frac{z - c}{z_1 - z} = \frac{z_1 - c}{z_1 - z} \\
            \zeta_3 &= \frac{w_4 - 1}{z - c}
        \end{align}
        \begin{equation}
            \mathrm{d}w_4 = (z - c) \dd \zeta_3
        \end{equation}
        \begin{align}
            I_{a,k} &= -(z - c)^{a-n} \int_{z_1 \in \overset{\frown}{AB}} (w_4 - 1)^{n-1-a} \nonumber\\
                &\qquad \times \left[ \frac{R^2}{z - c} \frac{w_4 - 1}{w_4} - (z - c)^* \right]^{n+k} \dd w_4 \nonumber\\
                &= -(z - c)^{a-n} \bigl[ (z - c)^* \bigr]^{n+k} \int_{z_1 \in \overset{\frown}{AB}} (w_4 - 1)^{n-1-a} \nonumber\\
                &\qquad \times \left[ \frac{w_4 - 1}{w_4} \left( \frac{R}{|z - c|} \right)^{2} - 1 \right]^{n+k} \dd w_4 \nonumber\\
                &= -(z - c)^{a-n} \bigl[ (z - c)^* \bigr]^{n+k} \sum_{j=0}^{n+k} \binom{n+k}{j} (-1)^{n+k+j} \nonumber\\
                &\qquad \times \left( \frac{R}{|z - c|} \right)^{2j} \int_{z_1 \in \overset{\frown}{AB}} \frac{(w_4 - 1)^{n-1-a+j}}{w_4^{\,j}} \dd w_4
        \end{align}

        Since $a \leq n$, the power of $w_4 - 1$ is at least $-1$, and it is $-1$ only for $a = n$ and $j = 0$. In this case,
        \begin{equation}
            \int_{z_1 \in \overset{\frown}{AB}} \frac{1}{w_4 - 1} \dd w_4 = \mathop{\log}\limits_{A \to B} \frac{z_A - z}{z_B - z} ,
        \end{equation}
        since $w_4 - 1 = (z - c)/(z_1 - z)$. Otherwise, we expand $(w_4 - 1)^{n-1-a+j}$:
        \begin{align}
            \int_{z_1 \in \overset{\frown}{AB}} &\frac{(w_4 - 1)^{n-1-a+j}}{w_4^{\,j}} \dd w_4 \nonumber\\
                &= \sum_{l=0}^{n-1-a+j} \binom{n-1-a+j}{l} (-1)^l \int_{z_1 \in \overset{\frown}{AB}} w_4^{\,n-1-a-l} \dd w_4 \nonumber\\
                &= \sum_{\substack{l=0 \\ l \neq n-a}}^{n-1-a+j} \binom{n-1-a+j}{l} \frac{(-1)^l}{n-a-l} \Bigl[ w_4^{\,n-a-l} \Bigr]_A^B \nonumber\\
                &\quad + \binom{n-1-a+j}{n-a} (-1)^{n-a} \Bigl[ \log w_4 \Bigr]_A^B .
        \end{align}
        I denote the variation of $\log$ from $A$ to $B$ continuously by $\mathop{\log}\limits_{A \to B}$. Beware that it is not necessarily the usual principal branch of the logarithm, as it could roll over $2\pi$.

        Conclusion: for a circular arc and $a \leq n$,
        \begin{align}
        \label{eq:arcs_de_cercle}
            I_{a,k} &= (z - c)^{a-n} \bigl[ (z - c)^* \bigr]^{n+k} \sum_{j=0}^{n+k} \binom{n+k}{j} \left( \frac{R}{|z - c|} \right)^{2j} \nonumber\\
                &\quad \times \Biggl\{ (-1)^{k+j+a+1} \binom{n-1-a+j}{n-a} \mathop{\log}\limits_{A \to B} \frac{(z_B - c) (z_A - z)}{(z_A - c) (z_B - z)} \nonumber\\
                &\quad + \sum_{\substack{l=0 \\ l \neq n-a}}^{n-1-a+j} \binom{n-1-a+j}{l} \frac{(-1)^{n+k+j+l+1}}{n-a-l} \nonumber\\
                &\qquad \times \Biggl[ \biggl( \frac{z_B - c}{z_B - z} \biggr)^{n-a-l} - \biggl( \frac{z_A - c}{z_A - z} \biggr)^{n-a-l} \Biggr] \Biggr\} ,
        \end{align}
        where, for $a = n$, the term $j = 0$ is replaced by $(-1)^{n+k} \bigl[ (z - c)^* \bigr]^{n+k} \mathop{\log}\limits_{A \to B} \dfrac{z_B - z}{z_A - z}$.

    \subsection{A numerically stable formula for $z$ near $c$}
        For $z$ close to $c$, equation~\ref{eq:arcs_de_cercle} is numerically unstable since we introduced divergent terms at $z = c$, which are just an artefact.
        Let us go back to the equation in $z_1$, equation~\ref{eq:arc_z1}, before any change of variable that divides by $z - c$.

        Let’s write $\zeta_6 = \dfrac{1}{z_1 - c}$.
        \begin{align}
            z_1 - z &= \frac{1 - (z - c)\, \zeta_6}{\zeta_6} \\
            \mathrm{d}z_1 &= -\frac{1}{\zeta_6^2} \dd \zeta_6
        \end{align}
        \begin{align}
            I_{a,k} &= -\int_{z_1 \in \overset{\frown}{AB}} \left[ R^2 \zeta_6 - (z - c)^* \right]^{n+k} \times \frac{\zeta_6^{\,n-1-a}}{\left[ 1 - (z - c)\, \zeta_6 \right]^{n+1-a}} \dd \zeta_6
        \end{align}
        \begin{align}
            \left[ R^2 \zeta_6 - (z - c)^* \right]^{n+k}
                &= \sum_{j=0}^{n+k} \binom{n+k}{j} (-1)^{n+k+j} R^{2j} \nonumber\\
                &\qquad \times \bigl[ (z - c)^* \bigr]^{n+k-j} \zeta_6^{\,j}
        \end{align}
        \begin{align}
            I_{a,k} &= -\sum_{j=0}^{n+k} \binom{n+k}{j} (-1)^{n+k+j} R^{2j} \bigl[ (z - c)^* \bigr]^{n+k-j} \nonumber\\
                &\qquad \times \int_{z_1 \in \overset{\frown}{AB}}
                   \frac{\zeta_6^{\,n-1-a+j}}{\left[ 1 - (z - c)\, \zeta_6 \right]^{n+1-a}} \dd \zeta_6
        \end{align}
        There is no division by $z - c$ anymore.

        \paragraph{If $a > n$.}
        $\left[ 1 - (z - c)\, \zeta_6 \right]^{a-n-1}$ is a polynomial, which we expand:
        \begin{align}
            & \int_{z_1 \in \overset{\frown}{AB}} \zeta_6^{\,n-1-a+j} \left[ 1 - (z - c)\, \zeta_6 \right]^{a-n-1} \dd \zeta_6 \nonumber\\
                &\quad = \sum_{l=0}^{a-n-1} \binom{a-n-1}{l} \bigl[ -(z - c) \bigr]^l \int_{z_1 \in \overset{\frown}{AB}} \zeta_6^{\,n-1-a+j+l} \dd \zeta_6 .
        \end{align}
        So, for $a > n$ and any $z$,
        \begin{align}
        \label{eq:arc_sans_pole}
            I_{a,k} &= -\sum_{j=0}^{n+k} \binom{n+k}{j} (-1)^{n+k+j} R^{2j} \bigl[ (z - c)^* \bigr]^{n+k-j} \nonumber\\
                &\qquad \times \sum_{l=0}^{a-n-1} \binom{a-n-1}{l} \bigl[ -(z - c) \bigr]^l \nonumber\\
                &\quad \times \frac{1}{n-a+j+l} \left[ \frac{1}{(z_B - c)^{n-a+j+l}} - \frac{1}{(z_A - c)^{n-a+j+l}} \right] ,
        \end{align}
        where the term $l = a - n - j$, if it exists, has
        \begin{equation*}
            \frac{1}{n-a+j+l} \left[ \frac{1}{(z_B - c)^{n-a+j+l}} - \frac{1}{(z_A - c)^{n-a+j+l}} \right]
        \end{equation*}
        replaced by $\mathop{\log}\limits_{A \to B} \dfrac{z_A - c}{z_B - c}$.

        \paragraph{If $a \leq n$.}
        Just like the cardinal sine in 1D-diffraction is a special function that has actually no singularity at $0$, let us use a special function\footnote{It is the hypergeometric function ${}_2F_1(n+1, p+1; p+2; w)/(p+1)$, see equation~15.3.1 in \cite{abramowitz1964handbook}. } that has no singularity at $0$. In this, I am following \cite{carlotti2014apodized}, who use a very similar hypergeometric function, ${}_2F_1$, for the disc of finite extension. For any natural integers $p$ and $n$,
        \begin{equation}
            \Psi_{p,n}(w) = \int_0^1 \frac{w_7^{\,p}}{(1 - w\, w_7)^{n+1}} \dd w_7 .
        \end{equation}
        For $|w| < 1$,
        \begin{equation}
            (1 - w\, w_7)^{-(n+1)} = \sum_{m=0}^{+\infty} \binom{n+m}{m} w^m w_7^{\,m}.
        \end{equation}
        \begin{equation}
            \Psi_{p,n}(w) = \sum_{m=0}^{+\infty} \binom{n+m}{m} \frac{w^m}{p+m+1}
        \end{equation}
        \begin{equation}
            \Psi_{p,n}(0) = \frac{1}{p+1}
        \end{equation}
        We use $\zeta_8 = w_7\, \zeta_6$:
        \begin{align}
            \zeta_6^{\,p+1}\, \Psi_{p,n}\bigl( (z - c)\, \zeta_6 \bigr)
                &= \int_0^{\zeta_6} \frac{\zeta_8^{\,p}}{\left[ 1 - (z - c)\, \zeta_8 \right]^{n+1}} \dd \zeta_8
        \end{align}
        This is a primitive without any division by $z - c$ of $\zeta_6^{\,p} \left[ 1 - (z - c)\, \zeta_6 \right]^{-(n+1)}$. Here, $p = n - 1 - a + j \geq 0$, except for $a = n$ and $j = 0$, where the integral is
        \begin{equation}
            \int_{z_1 \in \overset{\frown}{AB}} \frac{\dd \zeta_6}{\zeta_6 \left[ 1 - (z - c)\, \zeta_6 \right]}
                = -\mathop{\log}\limits_{A \to B} \frac{z_B - z}{z_A - z} .
        \end{equation}

        For $w \neq 0$, we can write $\Psi_{p,n}(w)$ in an analytic form.
        Let us write $w_9 = 1 - w\, w_7$.
        \begin{align}
            w_7 &= \frac{1 - w_9}{w} \\
            \mathrm{d}w_7 &= -\frac{1}{w} \dd w_9
        \end{align}
        \begin{equation}
            \Psi_{p,n}(w) = \frac{1}{w^{p+1}} \int_{1-w}^{1} \frac{(1 - w_9)^p}{w_9^{\,n+1}} \dd w_9
        \end{equation}
        \begin{equation}
            (1 - w_9)^p = \sum_{l=0}^{p} \binom{p}{l} (-1)^l\, w_9^{\,l}
        \end{equation}
        \begin{equation}
            \Psi_{p,n}(w) = \frac{1}{w^{p+1}} \sum_{l=0}^{p} \binom{p}{l} (-1)^l \int_{1-w}^{1} w_9^{\,l-n-1} \dd w_9
        \end{equation}
        \begin{align}
            \Psi_{p,n}(w) &= \frac{1}{w^{p+1}} \Biggl[ \sum_{\substack{l=0 \\ l \neq n}}^{p} \binom{p}{l} (-1)^l\, \frac{1 - (1 - w)^{l-n}}{l - n} \nonumber\\
                &\qquad - \binom{p}{n} (-1)^n \log(1 - w) \Biggr]
        \end{align}
        For $|z - c| < R$, $|w| = |z - c|/R < 1$, so $\operatorname{Re}(1 - w) > 0$.

        Beware that this closed form is not suitable for small $|w|$, that is, precisely for $z$ near $c$: the division by $w^{p+1}$ comes with a catastrophic cancellation in the bracket, so that at least $(p+1)\log_{10}(1/|w|)$ significant digits are lost. In double precision, for $p \leq 8$ and $n \leq 4$, the relative error of the closed form is about $10^{-4}$ for $|w| = 0.1$ and exceeds $100\%$ for $|w| = 0.02$, whereas it stays below $3 \times 10^{-10}$ for $|w| \geq 1/2$. In practice, $\Psi_{p,n}$ should thus be evaluated through its power series for $|w| < 1/2$, where fewer than 80 terms reach the machine precision, and through the closed form otherwise.

        Conclusion: for a circular arc, $a \leq n$, and $|z - c| < R$,
        \begin{align}
        \label{eq:arc_stable}
            I_{a,k} &= -\sum_{j=0}^{n+k} \binom{n+k}{j} (-1)^{n+k+j} R^{2j} \bigl[ (z - c)^* \bigr]^{n+k-j} \nonumber\\
                &\qquad \times \Biggl[ \frac{1}{(z_B - c)^{n-a+j}} \Psi_{n-1-a+j,\,n-a}\biggl( \frac{z - c}{z_B - c} \biggr) \nonumber\\
                &\qquad - \frac{1}{(z_A - c)^{n-a+j}} \Psi_{n-1-a+j,\,n-a}\biggl( \frac{z - c}{z_A - c} \biggr) \Biggr] ,
        \end{align}
        where, for $a = n$, the term $j = 0$ is replaced by 
        \begin{equation}
            (-1)^{n+k} \bigl[ (z - c)^* \bigr]^{n+k} \mathop{\log}\limits_{A \to B} \dfrac{z_B - z}{z_A - z}.
        \end{equation}

    \subsection{Validation: the case of the disc-shaped pupil}
    \label{ann:validation_pupille_circulaire}
        Let us look at the case of a circular pupil of radius $R$. We choose the system of coordinates in order to have the centre $c = 0$.
        We go a whole circle, so $A = B$.
        In equation~\ref{eq:arcs_de_cercle}, with $a = k = 0$ (no aberration), the brackets $\Bigl[ \bigl( (z_1 - c)/(z_1 - z) \bigr)^{n-l} \Bigr]_A^B$ vanish, and the logarithm is $\bigl[ \log w_4 \bigr]_A^B$.
        \begin{equation}
            w_4 = \frac{z_1}{z_1 - z}
        \end{equation}
        \begin{equation}
            \Bigl[ \log w_4 \Bigr]_A^B
                = \Bigl[ \log z_1 \Bigr]_A^B - \Bigl[ \log (z_1 - z) \Bigr]_A^B
        \end{equation}
        $z_1$ goes around the origin:
        \begin{equation}
            \Bigl[ \log z_1 \Bigr]_A^B = 2\im\pi
        \end{equation}
        If $z$ is inside the disc, $z_1 - z$ goes once around $0$; if $z$ is outside, it does not go around $0$.
        \begin{equation}
            \Bigl[ \log (z_1 - z) \Bigr]_A^B =
            \begin{cases}
                2\im\pi & \text{if } |z| < R \\
                0 & \text{if } |z| > R
            \end{cases}
        \end{equation}
        \begin{equation}
            \Bigl[ \log w_4 \Bigr]_A^B =
            \begin{cases}
                0 & \text{if } |z| < R \\
                2\im\pi & \text{if } |z| > R
            \end{cases}
        \end{equation}
        \begin{align}
            I_{0,0} &= \left( \frac{z^*}{z} \right)^{n} \sum_{j=0}^{n} \binom{n}{j}
                   \left( \frac{R}{|z|} \right)^{2j} \times (-1)^{j+1} \binom{n+j-1}{n} \Bigl[ \log w_4 \Bigr]_A^B
        \end{align}
        The term $j = 0$ vanishes, since $\binom{n-1}{n} = 0$.

        Conclusion: for a circular pupil, without aberration, for $|z| < R$,
        \begin{equation}
            E(-z) = 0 ,
        \end{equation}
        and for $|z| > R$,
        \begin{align}
            E(-z) &= (-1)^n \left( \frac{z^*}{z} \right)^{n} \times \sum_{j=1}^{n} (-1)^{j+1} \binom{n}{j} \binom{n+j-1}{n}
                     \left( \frac{R}{|z|} \right)^{2j}
        \end{align}
        This is a well-known result, which allows us to perform a sanity check: it is the same as \cite{carlotti2009phase} (appendix B) and \cite{fogarty2017polynomial} (up to a sign convention and a constant phase).\footnote{In \cite{fogarty2017polynomial}, the authors give closed-form expressions for charges 2, 4 and 6 and for an annular pupil with an apodisation polynomial in $r$. By contrast, the formulas of this article hold for any charge, any pupil whose edge is made of line segments and circular arcs, and any apodisation polynomial in $x$ and $y$; but they do not cover odd powers of $r$ that are covered in \cite{fogarty2017polynomial}.}

\section{Derivation of the field generated by the central imperfection}
\label{ann:occultation}
    \subsection{A series in the radius of the imperfection}
        Let us start from the definition of $E_{2n}^{\omega}$, and write $\TF{P}$ explicitly. Since $(z_1 + z) \cdot \zeta = \bigl[ (z_1 + z) \, \zeta^* + (z_1 + z)^* \, \zeta \bigr]/2$, the exponential splits into two factors, which we expand in power series; then, we write $\zeta = \rho \, \e{\im\theta}$:
        \begin{align}
            E_{2n}^{\omega}(z) &= \iint_\mathbb{P} P(z_1) \iint_{\rho < \omega} \e{-\im 2n\theta} \, \e{-\im 2\pi (z_1 + z) \cdot \zeta} \dda \zeta \dda z_1 \nonumber\\
                &= \iint_\mathbb{P} P(z_1) \iint_{\rho < \omega} \e{-\im 2n\theta} \, \e{-\im \pi (z_1 + z) \, \zeta^*} \, \e{-\im \pi (z_1 + z)^* \zeta} \dda \zeta \dda z_1 \nonumber\\
                &= \sum_{a, a' \geq 0} \frac{(-\im\pi)^{a+a'}}{a! \, a'!} \iint_\mathbb{P} P(z_1) \, (z_1 + z)^a \, \bigl[ (z_1 + z)^* \bigr]^{a'} \dda z_1 \nonumber\\
                &\quad \times \int_0^\omega \int_0^{2\pi} \e{-\im 2n\theta} \, \rho^{a+a'} \, \e{\im (a'-a) \theta} \, \rho \dd \theta \dd \rho .
        \end{align}
        The integral over $\theta$ is $2\pi$ if $a' - a = 2n$, and $0$ otherwise, so only the terms $a = k$, $a' = 2n + k$ remain:
        \begin{align}
            E_{2n}^{\omega}(z) &= 2\pi \sum_{k=0}^{+\infty} \frac{(-\im\pi)^{2n+2k}}{k! \, (2n+k)!} \int_0^\omega \rho^{2n+2k+1} \dd \rho \nonumber\\
                &\quad \times \iint_\mathbb{P} P(z_1) \, (z_1 + z)^k \, \bigl[ (z_1 + z)^* \bigr]^{2n+k} \dda z_1 \nonumber\\
                &= 2\pi \sum_{k=0}^{+\infty} \frac{(-\im\pi)^{2n+2k} \, \omega^{2n+2k+2}}{k! \, (2n+k)! \, (2n+2k+2)} \nonumber\\
                &\quad \times \iint_\mathbb{P} P(z_1) \, (z_1 + z)^k \, \bigl[ (z_1 + z)^* \bigr]^{2n+k} \dda z_1 ,
        \end{align}
        which is equation~\ref{eq:occultation}, since $(-\im\pi)^{2n+2k} = (-1)^{n+k} \pi^{2n+2k}$.

   \subsection{The moments of the pupil}
        In equation~\ref{eq:occultation}, the pupil only appears through the integral of $P(z_1) \, (z_1 + z)^k \, \bigl[ (z_1 + z)^* \bigr]^{2n+k}$. By expanding $(z_1 + z)^k$ and $\bigl[ (z_1 + z)^* \bigr]^{2n+k}$ with the binomial formula, the powers of $z$ come out of the integral:
        \begin{align}
        \label{eq:moments}
            &\iint_\mathbb{P} P(z_1) \, (z_1 + z)^k \, \bigl[ (z_1 + z)^* \bigr]^{2n+k} \dda z_1 \nonumber\\
                &\quad = \iint_\mathbb{P} P(z_1) \sum_{p=0}^{k} \binom{k}{p} z^{k-p} \, z_1^{\,p} \sum_{q=0}^{2n+k} \binom{2n+k}{q} z^{*\,(2n+k-q)} \, z_1^{*\,q} \dda z_1 \nonumber\\
                &\quad = \sum_{p=0}^{k} \sum_{q=0}^{2n+k} \binom{k}{p} \binom{2n+k}{q} \, z^{k-p} \, z^{*\,(2n+k-q)} \times \iint_\mathbb{P} P(z_1) \, z_1^{\,p} \, z_1^{*\,q} \dda z_1 .
        \end{align}
        The integrals
        \begin{equation}
            M_{p,q} = \iint_\mathbb{P} P(z_1) \, z_1^{\,p} \, z_1^{*\,q} \dda z_1
        \end{equation}
        are the moments of the pupil. They are calculated once and for all for a given pupil, and then, at each order in $\omega$, $E_{2n}^{\omega}$ is a polynomial in $z$ and $z^*$.

        For $P$ polynomial,
        \begin{equation}
            P(z_1) = \sum_{r, s} P_{r,s} \, z_1^{\,r} \, z_1^{*\,s} ,
        \end{equation}
        so that
        \begin{equation}
            M_{p,q} = \sum_{r, s} P_{r,s} \iint_\mathbb{P} z_1^{\,p+r} \, z_1^{*\,(q+s)} \dda z_1 ,
        \end{equation}
        and we only need the integrals over the pupil of the monomials $z_1^{\,p} \, z_1^{*\,q}$; for a segmented pupil, with a different polynomial on each segment, these integrals are calculated on each segment and summed. By Green's theorem,
        \begin{equation}
            \iint_\mathbb{P} z_1^{\,p} \, z_1^{*\,q} \dda z_1 = \frac{1}{2\im (q+1)} \oint_{\partial \mathbb{P}} z_1^{\,p} \, z_1^{*\,(q+1)} \dd z_1 .
        \end{equation}

        On a line segment $[AB]$, as in appendix~\ref{ann:segment}, $z_1^* = s_0 + b(z_A, z_B) \, z_1$, with
        \begin{equation}
            s_0 = z_A^* - b(z_A, z_B) \, z_A ,
        \end{equation}
        so that
        \begin{align}
        \label{eq:defaut_central_segment}
            & \int_{[AB]} z_1^{\,p} \, z_1^{*\,(q+1)} \dd z_1 = \int_{[AB]} z_1^{\,p} \, \bigl[ s_0 + b(z_A, z_B) \, z_1 \bigr]^{q+1} \dd z_1 \nonumber\\
                &\quad = \sum_{j=0}^{q+1} \binom{q+1}{j} \, b(z_A, z_B)^j \, s_0^{\,q+1-j} \int_{z_A}^{z_B} z_1^{\,p+j} \dd z_1 \nonumber\\
                &\quad = \sum_{j=0}^{q+1} \binom{q+1}{j} \, b(z_A, z_B)^j \, s_0^{\,q+1-j} \times \frac{z_B^{\,p+j+1} - z_A^{\,p+j+1}}{p+j+1} .
        \end{align}

        On a circular arc $\overset{\frown}{AB}$ of centre $c$ and radius $R$, as in appendix~\ref{ann:arc}, $z_1 = u + c$ and $z_1^* = R^2/u + c^*$, with $u = z_1 - c$, $u_A = z_A - c$ and $u_B = z_B - c$, so that
        \begin{align}
        \label{eq:defaut_central_arc}
            & \int_{\overset{\frown}{AB}} z_1^{\,p} \, z_1^{*\,(q+1)} \dd z_1 = \int_{u_A}^{u_B} (u + c)^p \left( \frac{R^2}{u} + c^* \right)^{q+1} \dd u \nonumber\\
                &\quad = \sum_{l=0}^{p} \sum_{j=0}^{q+1} \binom{p}{l} \binom{q+1}{j} \, c^{p-l} \, R^{2j} \, c^{*\,(q+1-j)} \times \int_{u_A}^{u_B} u^{l-j} \dd u \nonumber\\
                &\quad = \sum_{l=0}^{p} \sum_{j=0}^{q+1} \binom{p}{l} \binom{q+1}{j} \, c^{p-l} \, R^{2j} \, c^{*\,(q+1-j)} \times \frac{u_B^{\,l-j+1} - u_A^{\,l-j+1}}{l-j+1} ,
        \end{align}
        where the term $l - j = -1$ is replaced by $\im \, \Delta\theta$, $\Delta\theta$ being the angle of the arc, positive if it is travelled anticlockwise and negative otherwise.

\section{Derivation of the effect of the finite extension of the vortex phase mask}\label{ann:extension_finie}
    \subsection{The kernel}
        The kernel is the Fourier transform of the vortex phase mask of radius $\Omega$:
        \begin{equation}
            K_{2n}^{\Omega}(w) = \iint_{\rho < \Omega} \e{-\im 2n\theta} \, \e{-\im 2\pi w \cdot \zeta} \dda \zeta .
        \end{equation}
        We want to calculate it in polar coordinates, first over $\theta$, then over $\rho$. With $w = |w| \, \e{\im\varphi}$ and $\zeta = \rho \, \e{\im\theta}$,
        \begin{equation}
            w \cdot \zeta = |w| \, \rho \cos(\theta - \varphi) ,
        \end{equation}
        so that
        \begin{equation}
            K_{2n}^{\Omega}(w) = \int_0^\Omega \int_0^{2\pi} \e{-\im 2n\theta} \, \e{-\im 2\pi |w| \rho \cos(\theta - \varphi)} \, \rho \dd \theta \dd \rho .
        \end{equation}
        With $\theta' = \theta - \varphi$, the integral over $\theta$ is a Bessel function of the first kind (equation~9.1.21 in \citealt{abramowitz1964handbook}):
        \begin{equation}
            \int_0^{2\pi} \e{-\im m \theta'} \, \e{-\im x \cos\theta'} \dd \theta' = 2\pi (-\im)^m J_m(x) ,
        \end{equation}
        here with $m = 2n$ and $(-\im)^{2n} = (-1)^n$, so that
        \begin{equation}
            K_{2n}^{\Omega}(w) = 2\pi (-1)^n \, \e{-\im 2n\varphi} \int_0^\Omega J_{2n}(2\pi |w| \rho) \, \rho \dd \rho .
        \end{equation}
        Finally, with $x = 2\pi |w| \rho$,
        \begin{equation}
            K_{2n}^{\Omega}(w) = \frac{(-1)^n \, \e{-\im 2n\varphi}}{2\pi |w|^2} \int_0^{2\pi\Omega |w|} x \, J_{2n}(x) \dd x ,
        \end{equation}
        which is equation~\ref{eq:noyau_fini}.
    \subsection{The reduction to the boundary}
        Let $P$ be constant on each segment. By Green's theorem, segment by segment,
        \begin{equation}
            \iint_\mathbb{P} K_{2n}^{\Omega}(z_1 + z) \dda z_1 = \frac{1}{2\im} \oint_{\partial\mathbb{P}} \Phi(z_1 + z) \dd z_1
        \end{equation}
        for any $\Phi$ such that $\partial \Phi / \partial w^* = K_{2n}^{\Omega}$ with no singularity. Let us look for $\Phi$ of the form
        \begin{equation}
            \Phi(w) = \frac{w^{*\,n}}{w^{n+1}} \, h(w w^*) .
        \end{equation}
        Since $\e{-\im 2n\varphi} = (w^* / w)^n$, $K_{2n}^{\Omega}(w) = w^{*\,n-1} \, w^{-n-1} \, s f(s)$, with $s = w w^* = |w|^2$ and
        \begin{equation}
            f(s) = 2\pi (-1)^n \int_0^\Omega J_{2n}\bigl( 2\pi \sqrt{s} \rho \bigr) \, \rho \dd \rho ,
        \end{equation}
        and
        \begin{equation}
            \frac{\partial \Phi}{\partial w^*} = \frac{w^{*\,n-1}}{w^{n+1}} \bigl[ n \, h(s) + s \, h'(s) \bigr] = \frac{w^{*\,n-1}}{w^{n+1}} \, \frac{1}{s^{n-1}} \frac{\dd}{\dd s} \bigl[ s^n h(s) \bigr] ,
        \end{equation}
        so that we need $\bigl[ s^n h(s) \bigr]' = s^n f(s)$. With $\sigma = r^2$, and since $\bigl[ x^{m+1} J_{m+1}(x) \bigr]' = x^{m+1} J_m(x)$ (equation~9.1.30 in \citealt{abramowitz1964handbook}),
        \begin{align}
            s^n h(s) &= \int_0^s \sigma^n f(\sigma) \dd \sigma \nonumber\\
                &= 2\pi (-1)^n \int_0^\Omega \rho \int_0^{\sqrt{s}} 2 r^{2n+1} J_{2n}(2\pi r \rho) \dd r \dd \rho \nonumber\\
                &= 2\pi (-1)^n \int_0^\Omega \rho \, \frac{2 \, s^{n+1/2} \, J_{2n+1}\bigl( 2\pi \sqrt{s} \rho \bigr)}{2\pi\rho} \dd \rho \nonumber\\
                &= \frac{(-1)^n \, s^n}{\pi} \int_0^{2\pi\Omega\sqrt{s}} J_{2n+1}(x) \dd x .
        \end{align}
        Since $J_{m-1} - J_{m+1} = 2 J_m'$ (equation~9.1.27 in \citealt{abramowitz1964handbook}), $J_0(0) = 1$ and $J_{2k}(0) = 0$ for $k \geq 1$,
        \begin{equation}
            \int_0^y J_{2n+1}(x) \dd x = 1 - J_0(y) - 2 \sum_{k=1}^{n} J_{2k}(y) ,
        \end{equation}
        so that
        \begin{equation}
            \Phi(w) = \frac{(-1)^n}{\pi} \, \frac{w^{*\,n}}{w^{n+1}} \biggl[ 1 - J_0\bigl( 2\pi\Omega|w| \bigr) - 2 \sum_{k=1}^{n} J_{2k}\bigl( 2\pi\Omega|w| \bigr) \biggr] .
        \end{equation}
        The bracket behaves as $|w|^{2n+2}$ near $w = 0$, so that $\Phi$ has no singularity, and we get equation~\ref{eq:masque_fini_bord}.

\section{On the usage of generative artificial intelligence in the making of this article}
	\label{ann:usage_IA}
	At the time of writing, the topic of the usage of generative “artificial intelligence” (for lack of a better term, but I have come to find that this term is very much deserved) tools has provoked much turmoil lately, particularly in mathematics but also in mathematics-adjacent fields, I think it is a good practice to disclose in as much detail the use I made of such tools, hereafter called A.I.
	
	During the elaboration of this paper, I used Semia, which is the in-house ONERA IA, Sonnet, and Opus 5.5, to which I got a free access through Anthropic’s Claude for scientists programme. 
	For 	tasks such as questions on \LaTeX, the English syntax, or typesetting in \LaTeX a few pages of handwritten equations, I used either Semia or Sonnet.
	
	For most tasks that require at least PhD-student level capabilities (although one could argue that typesetting equations is one of the many things one learns during a typical PhD in astronomy), I used the high and extra high settings of Opus 5.5. Those tasks include, in this paper :
	\begin{enumerate}
		\item Assistance with the bibliography. There were two kinds of ways A. I. was useful. The first kind was to help translate a paper, \cite{Mikhlin1936}, because I could read Riesz’s French and Tricomi’s Italian, but Mikhlin’s Russian was a much trickier affair. The second kind was to find some things in the literature out of my domain of expertise, in particular to properly attribute \cite{astala2009elliptic} for the analytic expression of pistons on a polygon in charge 2, which I would never have found without A. I.
		\item The creation of figure~\ref{fig:vortex}. I would never have had the patience to fight TikZ to produce such a figure.
		\item Help with some tricky calculations. It could look like “Hmm, I’m not sure what I should do; would such or such kind of change of variable work?”, and the A. I. would then take some time and tell me whether it would work or not. Remarkably, there were both false positives and false negatives, though!
		For example, I obtained the analytic expression for a segment, for any even charge, with a piston, by myself, with just a little bit of acceleration by the A. I., and same with the unstable expression for a circular arc; but I’m not sure I would have managed to find the expression for a circular arc with a polynomial aberration beyond tip-tilt without A. I., and I am pretty sure that I would not have found the stable expression. Anyway, I personally wrote, checked and understood all calculations that were not originally mine, mainly in C.2 and the end of 5.2.2. 
		\item Help with the corrections of the paper after I wrote it. I am the one who wrote the paper, I did not delegate it to the machine, first as a matter of principle, second because I much prefer the way I write scientific papers to the way A. I. write them (and I do not have a high opinion of my writing, especially in English).
		\item The numerical implementation of the analytic expression for section 6 was performed entirely by an A. I. with minimal supervision from me. I just decided the general architecture of the program.
	\end{enumerate}
			
\end{appendix}
\end{document}